\documentclass[pdflatex,sn-mathphys-num]{sn-jnl}

\usepackage[utf8]{inputenc}
\usepackage{graphicx}
\usepackage{multirow}
\usepackage{amsmath,amssymb,amsfonts}
\usepackage{amsthm}
\usepackage{mathrsfs}
\usepackage[title]{appendix}
\usepackage{xcolor}
\usepackage{textcomp}
\usepackage{manyfoot}
\usepackage{newunicodechar}
\newunicodechar{ }{\,}
\usepackage{booktabs}
\usepackage{algorithm}
\usepackage{algorithmicx}
\usepackage{algpseudocode}
\usepackage{listings}
\usepackage{color}
\usepackage{soul}

\theoremstyle{thmstyleone}

\theoremstyle{thmstyletwo}

\theoremstyle{thmstylethree}

\begin{document}

\title[Article Title]{Pressure-induced intrinsic electrical memory in the magnetic semimetal EuCd$_2$P$_2$}

\author[1]{\fnm{Anukriti} \sur{Ghimire}}\email{u1373596@utah.edu}

\author[2]{\fnm{Alexander C.} \sur{Mark}}\email{amark5@uic.edu}
\equalcont{These authors contributed equally to this work.}

\author[1]{\fnm{Can} \sur{Bakir}}\email{john.bakir@utah.edu}
\equalcont{These authors contributed equally to this work.}

\author[3]{\fnm{Ethan P.} \sur{Shapera}}\email{es31412718@gmail.com}

\author[4]{\fnm{Jacob Kjeldahl} \sur{Jensen}}\email{jacobkjeldahl.jensen@utah.edu}

\author[5]{\fnm{Sudhaman R.} \sur{Balguri}}\email{balguri@bc.edu}

\author[5]{\fnm{Mira B.} \sur{Mahendru}}\email{mahendru@bc.edu}

\author[1]{\fnm{Tushar} \sur{Bhowmick}}\email{tushardu33@gmail.com}

\author[6]{\fnm{Eduardo H. T.} \sur{Poldi}}\email{poldi@anl.gov}

\author[2]{\fnm{Kui} \sur{Wang}}\email{kuiwang2@uic.edu}

\author[1]{\fnm{Audrey} \sur{Glende}}\email{audreyglende@gmail.com}

\author[1]{\fnm{Willis} \sur{Holle}}\email{willis.holle@utah.edu}

\author[1]{\fnm{Mason} \sur{Burden}}\email{burden@stanford.edu}

\author[1]{\fnm{Connor} \sur{Poggemann}}\email{connor.poggemann@utah.edu}

\author[2]{\fnm{Ravhi} \sur{Kumar}}\email{ravhi@uic.edu}

\author[7]{\fnm{Curtis} \sur{Kenney-Benson}}\email{curtkb@anl.gov}

\author[7]{\fnm{Dean} \sur{Smith}}\email{deansmith@anl.gov}

\author[4]{\fnm{Luisa} \sur{Whittaker-Brooks}}\email{luisa.whittaker@utah.edu}

\author[8,9]{\fnm{Elbio} \sur{Dagotto}}\email{edagotto@utk.edu}

\author[3]{\fnm{Eva} \sur{Zurek}}\email{ezurek@buffalo.edu}

\author[5]{\fnm{Fazel} \sur{Tafti}}\email{fazel.tafti@bc.edu}

\author[6,10]{\fnm{Russell J.} \sur{Hemley}}\email{rhemley@uic.edu}

\author*[1]{\fnm{Shanti} \sur{Deemyad}}\email{shanti.deemyad@utah.edu}

\affil*[1]{\orgdiv{Department of Physics and Astronomy}, \orgname{University of Utah}, \orgaddress{\city{Salt Lake City}, \state{UT}, \postcode{84112} \country{USA}}}

\affil[2]{\orgdiv{Department of Physics} \orgname{University of Illinois Chicago}, \orgaddress{\city{Chicago}, \state{IL}, \postcode{60607} \country{USA}}}

\affil[3]{\orgdiv{Department of Chemistry}, \orgname{University at Buffalo, SUNY}, \orgaddress{\city{Buffalo}, \state{NY}, \postcode{14260} \country{USA}}}

\affil[4]{\orgdiv{Department of Chemistry}, \orgname{University of Utah}, \orgaddress{\city{Salt Lake City}, \state{UT}, \postcode{84112} \country{USA}}}

\affil[5]{\orgdiv{Department of Physics}, \orgname{Boston College}, \orgaddress{\city{Chestnut Hill}, \state{MA},  \postcode{02467}, \country{USA}}}
\affil[6]{\orgdiv{Materials Science Division}, \orgname{Argonne National Laboratory}, \orgaddress{\city{Lemont}, \state{IL}, \postcode{60439}, \country{USA}}}
\affil[7]{\orgdiv{High Pressure Collaborative Access Team, X-ray Science Division}, \orgname{Argonne National Laboratory}, \city{Lemont}, \state {IL},  \postcode{60439},  \country{USA}}

\affil[8]{\orgdiv{Department of Physics and Astronomy}, \orgname{University of Tennessee}, \orgaddress{\city{Knoxville}, \state{TN}, \postcode{37996}, \country{USA}}}

\affil[9]{\orgdiv{Materials Science and Technology Division}, \orgname{Oak Ridge National Laboratory}, \orgaddress{\city{Oak Ridge}, \state{TN}, \postcode{37831}, \country{USA}}}

\affil[10]{\orgdiv{Departments of Physics, Chemistry, and Earth and Environmental Sciences}, \orgname{University of Illinois Chicago}, \city{Chicago},\state{IL},  \postcode{60607},  \country{USA}}

\maketitle

\begin{abstract}

Electronic memory usually resides in devices, where engineered slow degrees of freedom make the electrical response history dependent, a behavior not expected of a single crystal. Here we show that pressure gives a single crystal of the magnetic semimetal EuCd$_2$P$_2$ such a response. Above $\sim$4.5~GPa, robust, reproducible current--voltage loops remain open: under microampere drive, the zero-current voltage reaches approximately $\pm3$~V, its sign set by the preceding current. Pressure both creates distinct transport branches, selected by AC or DC excitation, and slows the relaxation between them by at least two orders of magnitude, to $\sim$0.3~s. A modest magnetic field suppresses the effect. High-pressure X-ray diffraction reveals no structural transition, while first-principles calculations show closely competing ferromagnetic and antiferromagnetic configurations. That such reproducibility arises without engineering points to a well-defined intrinsic state, suggesting that memory, today built into devices, could be designed into the competing-state kinetics of correlated materials.

\end{abstract}

\maketitle

\section*{Main}

Correlated electron materials are usually described by the states they adopt---superconducting, magnetically ordered, charge ordered---and by the boundaries between them~\cite{Dagotto2001PhysRep,Imada1998RMP,Dagotto2005Science,Tokura1999JMMM}. Near those boundaries, however, a second question becomes equally important: how rapidly can the system move between competing states? In colossal-magnetoresistance (CMR) manganites~\cite{Salamon2001RMP,Ramirez1997JPCM,Uehara1999Nature,Fath1999Science,kuwahara1996striction,Mayr2001PRL}, this motion can take seconds or longer, producing glassy relaxation, aging and memory~\cite{Levy2002,Sievers2019,Krivoruchko2016JMMM}. In these systems, memory is encoded primarily in distinct resistive states selected by temperature, magnetic field or electrical excitation~\cite{Asamitsu1997Nature,Song2006PRB}, so the voltage still vanishes when the current does. A different form of electrical memory---a history-dependent voltage or electrical state---is usually built into devices, where it is carried by mobile ions, trapped charge or magnetic textures~\cite{Waser2007NatMater,Yang2013NatNano,Zhao2014Materials,Zafar2003JAP,Mielke2004TDMR,Graham2026PRL}. Whether a single crystal, without engineered interfaces, can develop comparable memory through the dynamics of its own competing correlated states remains an open question.

Pressure offers a way to address this question, because it shifts the balance between competing states continuously without changing composition~\cite{Mao2018RMP,Baldini2015PNAS,Neumeier1995PRB}, so that their kinetics can be tuned rather than merely observed. EuCd$_2$P$_2$, a stoichiometric layered semimetal, is well suited for this test: it orders antiferromagnetically at $T_\mathrm{N}\approx11$~K yet shows CMR, reflecting strong coupling between charge transport and Eu magnetism~\cite{Wang2021AdvMater,Usachov2024PRB,Zhang2023PRB,Homes2023PRB}, and competing magnetic correlations and magnetic-polaron formation place it close to a balance between antiferromagnetic (AFM) and ferromagnetic (FM) states~\cite{Wang2021AdvMater,Sunko2023PRB,Kopp2026NPJQM,Grafenhorst2026arXiv,Chen2024PRB}.

We find that, under pressure, EuCd$_2$P$_2$ develops such memory. Above $\sim$4.5~GPa the crystal still carries a voltage as the current through it passes through zero, with a sign that records the previous current, and AC and DC probes no longer measure the same resistance. By following this response with frequency, magnetic field and pressure, we show that it reflects a relaxation that compression slows into the window of ordinary transport measurements, and that it remains tied to the magnetic degrees of freedom. The response develops smoothly, without the switching threshold of pulse-switched hidden states in 1T-TaS$_2$~\cite{Vaskivskyi2016NatCommun} or depinning-controlled memory in sliding charge-density waves~\cite{Fleming1986PRB}, and, unlike the dynamics of organic charge-cluster glasses~\cite{kagawa2013charge}, its timescale is set by pressure. Pressure thus controls not only the balance between competing states in EuCd$_2$P$_2$, but the timescale on which the material moves between them, exposing an intrinsic electronic memory that is hidden when those dynamics are fast.

\section*{Results}
\label{sec:results}

\subsection*{Pressure makes the resistance depend on the probe}

EuCd$_2$P$_2$ consists of triangular Eu$^{2+}$ layers separated by [Cd$_2$P$_2$]$^{2-}$ bilayers (Fig.~1a). We measured single crystals in a diamond anvil cell with a quasi-hydrostatic KBr pressure medium, using four terminals in a van der Pauw configuration for all measurements (Fig.~1b,c; Methods). At ambient pressure, measured on a separate crystal outside the cell, low-frequency AC (1.5~Hz) and DC measurements follow closely similar temperature dependences (Fig.~2b), as expected for an ordinary conductor; phase-sensitive measurements resolve only a weak delayed component near the resistance maximum (Supplementary Note~3). Compression changes this qualitatively. Rather than simply shifting the CMR anomaly, pressure broadens and restructures the resistance response (Fig.~2a), and by 4.5--6~GPa AC and DC measurements made at the same pressure, temperature and field no longer follow the same resistance curve (Fig.~2c). The AC response remains a smooth single branch. Near the resistance maximum, DC excitation instead accesses an additional low-resistance branch, giving rise to a pronounced minimum, and at higher temperature the DC curve develops a broad shoulder that the AC response lacks.

At $\sim$35~K and 6~GPa, both the in-phase (dissipative) component and the full magnitude of the AC impedance are substantially larger than the DC resistance, even though the AC excitation (10~$\mu$A peak, $\approx$7~$\mu$A rms) is much larger than the DC current (0.5~$\mu$A). For an ohmic conductor the AC and DC resistances would coincide. Here the DC resistance decreases smoothly and reversibly with increasing current (Supplementary Fig.~S5), so the larger AC amplitude should, if anything, give a lower resistance; it gives a higher one. The separation therefore reflects neither the excitation amplitude nor a phase rotation within the complex AC response, but distinct transport branches accessed by alternating and sustained excitation. These branches recur over repeated temperature and current cycles and are separated by resistance differences far exceeding the measurement uncertainty, and they provide the first indication that pressure drives slow transport dynamics into the experimental window.

In a narrow window (22.5--24.5~K) the four-terminal DC voltage reverses sign (Fig.~2c, inset). A negative four-terminal resistance does not imply a negative resistivity; it arises when the current distribution between the contacts changes, as expected for a spatially inhomogeneous conducting state, and we interpret it as evidence of current redistribution rather than as an intrinsic property. Phase-sensitive measurements point to the same regime: at 4.5 and 5.1~GPa the lock-in phase passes beyond $-90^\circ$ within restricted temperature intervals, so that the in-phase component becomes negative (Supplementary Fig.~S1d and Supplementary Note~4); we interpret these excursions as signatures of a strongly nonstationary response, not of a negative static resistance. We use the term multistate transport for these experimentally distinguishable branches, without implying that each corresponds to a distinct thermodynamic phase.

\subsection*{The crystal holds a voltage at zero current}

Above approximately 4.5~GPa, the current--voltage characteristics develop large hysteretic loops (Fig.~3a), and the loops do not pass through the origin. At 30~K and 6~GPa, as a $\pm$10~$\mu$A sweep passes back through zero current, the crystal retains a voltage of about $+3$~V after a positive excursion and about $-3$~V after a negative one (Fig.~3b): the material holds a memory of the last current applied. This behavior is reproducible. Sweeps begun toward positive or toward negative current settle onto the same loop (Fig.~3b), ten consecutive cycles at 5.7~GPa collapse onto a single trajectory (Supplementary Fig.~S2a), and large loops are present at 4.5, 5.7 and 6~GPa (Fig.~3a and Supplementary Fig.~S2a,c).

The opening is not produced by the contacts or by the measurement circuit. All voltages are measured four-terminal, so the voltage leads carry no current and a capacitance at the current contacts cannot generate the signal; a capacitance in the measurement circuit would have to be $\sim$0.4~$\mu$F to produce the opening (Supplementary Note~1). The slow response therefore resides within the crystal. Nor is it the loop of a resistive switch, which in the ideal case is pinched at zero current~\cite{Waser2007NatMater,Yang2013NatNano}. Open loops in real resistive-switching devices arise from capacitive effects, polarization or an internal electromotive force~\cite{Sun2020MTA,Valov2013NatCommun}, whereas here the hysteresis is concentrated near the transport anomaly and is quenched by fields of order 0.5~T (Fig.~4e), pointing to an electronic rather than ionic origin. At ambient pressure, by contrast, the current--voltage characteristics at 1~Hz are reversible, and weak loops appear only near 97~Hz, consistent with the stray capacitance of the ambient-pressure measurement circuit (Fig.~3c; Supplementary Note~3).

The response relaxes. Quasi-static DC sweeps retrace themselves at every ramp rate (Supplementary Fig.~S5), and the hysteresis depends strongly on drive frequency: at 5.7~GPa and 26~K the loop area is $\approx$12~$\mu$W at 0.37~Hz, $\approx$18~$\mu$W at 6.1~Hz and only $\approx$1.5~$\mu$W at 97.6~Hz (Fig.~3d). The hysteresis therefore reflects a finite relaxation time, quantified below. The loops are concentrated in a narrow temperature interval near the transport anomaly, with weaker loops persisting to higher temperature (Supplementary Figs.~S6 and S7). The continuous loop morphology and microampere current scale distinguish this behavior from threshold switching associated with filament formation or ionic migration~\cite{Waser2007NatMater,Yang2013NatNano} and from abrupt current-driven switching of percolative paths in phase-separated manganites~\cite{Song2006PRB,Yang2006PRB}.

\subsection*{A magnetic field reshapes and suppresses the response}

A magnetic field provides an independent probe of the pressure-evolved response (Fig.~4). Rather than simply suppressing the resistance anomaly, it reshapes the transport in qualitatively different ways as pressure increases. At 2.1~GPa, the sharp low-temperature resistance maximum is suppressed by the field, while a second, broader feature develops at higher temperature before being suppressed at larger fields (Fig.~4a), reminiscent of the polaron-percolation mechanism proposed at ambient pressure~\cite{Wang2021AdvMater,Kopp2026NPJQM}. At 4.2~GPa, the field dependence becomes non-monotonic: low fields enhance parts of the anomaly, whereas larger fields suppress and broaden it (Fig.~4b), so the field shifts the balance among competing transport channels rather than acting through a single magnetoresistance mechanism.

By 6~GPa the magnetoresistance is predominantly negative, yet the AC and DC responses remain qualitatively different. Under DC excitation, a low-resistance valley persists at all fields studied, shifting to higher temperature and broadening with field to span approximately 35--50~K at 2.5~T (Fig.~4c, inset, and Fig.~4f). At low fields this valley coincides with the strongly hysteretic current--voltage response, whose return branches show a negative differential slope (Fig.~3a,b). The AC resistance, by contrast, retains a smooth maximum that the field progressively suppresses and broadens, without developing the valley (Fig.~4d,f). The hysteresis is especially sensitive to field: at 5.7~GPa the loop area is sharply peaked near 30~K at low field and is suppressed by fields of order 0.5~T (Fig.~4e). Rather than simply reducing the resistance, the field changes the balance between competing transport configurations, tying the multistate transport to an underlying magnetic competition.

\subsection*{Pressure slows the relaxation into the measurement window}

The frequency dependence of the loops shows that the retained voltage is governed by a relaxation time that pressure slows (Fig.~5). Frequency--temperature maps of the loop area at 3, 4.5 and 5.7~GPa, on a common scale, show a dynamical regime emerging under compression: the hysteresis is largest in the sub-hertz-to-few-hertz range, is confined to a narrow temperature window that strengthens and shifts with pressure, and collapses at higher frequencies (Fig.~5a--c). At ambient pressure the dominant response relaxes faster than $\sim$1~ms. The ambient- and high-pressure measurements were performed on different crystals in different setups, but the ambient phase-sensitive response resolves a weak component that the measurement circuit cannot account for: at equal resistance, the phase on the low-temperature side of the resistance maximum is several times larger than on the high-temperature side, which corresponds, within the analysis below, to a characteristic timescale of a few milliseconds (Supplementary Note~3). The delayed component is therefore present at ambient pressure but weak and fast; pressure slows it and brings it into the window of ordinary electrical measurements.

To quantify this evolution, we extract the relaxation time $\tau$ independently from the AC phase, using a phenomenological Debye relaxation model, and from the frequency dependence of the loop area (Fig.~5d; Methods). At 5.7~GPa, $\tau$ reaches $\sim$0.3~s. Although the precise values depend on the fitting procedure and experimental protocol, the two analyses agree near the maximum of $\tau$, and comparison with the upper bound on the dominant ambient-pressure relaxation time indicates a slowing of at least two orders of magnitude. The maximum of $\tau$ lies at a lower temperature than the resistance maximum, so the slow dynamics are not governed directly by the equilibrium transport anomaly (Fig.~5d). Both the hysteresis and the relaxation time respond to magnetic field, the loop area more strongly than $\tau$ (Figs.~4e and 5e; Supplementary Fig.~S2c,d), so the slow dynamics remain coupled to the underlying magnetic correlations.

\subsection*{No structural transition, but nearly degenerate magnetic states}

To examine the structural evolution accompanying the pressure-dependent transport, we performed synchrotron X-ray diffraction to approximately 15~GPa (Supplementary Fig.~S3). The diffraction patterns evolve smoothly under compression, with no evidence for symmetry breaking, peak splitting, or discontinuous changes in lattice parameters across the pressure range where the transport becomes strongly nonlinear. The anomalous transport therefore develops within a smoothly evolving crystallographic structure, with no evident pressure-induced structural transition over the measured range.

To examine the competing magnetic interactions, we performed first-principles calculations using computationally determined lattice parameters at each pressure (Fig.~6a,b; Methods). Compression tunes the energy difference between the A-type antiferromagnetic and ferromagnetic configurations, which cross near 2~GPa as the interlayer coupling $J_\mathrm{out}$ changes sign (Fig.~6a,b); above the crossing the two remain within $\sim$0.1~meV per atom up to $\sim$6~GPa (Fig.~6b). A pressure-induced change from antiferromagnetic to ferromagnetic order near 2~GPa has been observed in the related compound EuCd$_2$As$_2$~\cite{Gati2021PRB}. The calculations are not intended to model the non-equilibrium transport. They establish that pressure tunes EuCd$_2$P$_2$ into a regime where several magnetic configurations are nearly degenerate (schematic in Fig.~6c), a natural framework for the sensitivity of the transport to weak electrical and magnetic perturbations. They do not explain why the slow dynamics appear only above $\sim$4.5~GPa, well above the calculated crossing; addressing this will require a finite-temperature treatment of the competing states.

Because the calculated ground state above $\sim$2~GPa is ferromagnetic, conventional switching of ferromagnetic domains could in principle produce hysteresis. The hysteresis observed here, however, is driven by microampere currents at zero applied field, is concentrated around the transport anomaly rather than extending to low temperature, and is suppressed by fields of order 0.5~T (Fig.~4e), which argues against simple domain switching as its origin.

\section*{Discussion}
\label{sec:discussion}

A single crystal, measured four-terminal and without engineered interfaces, thus shows electrical signatures normally associated with a device: a voltage that remains as the current passes through zero, a resistance that depends on the probe, and current--voltage loops that reproduce from cycle to cycle. These signatures emerge as pressure creates distinct transport branches and slows the crystal's relaxation between them into the measurement window, and they remain coupled to its magnetic degrees of freedom. In devices, such reproducibility is engineered, through a state variable with a few well-defined minima and a limited drive, and it is lost where the state variable forms stochastically, as for conducting filaments~\cite{Waser2007NatMater,Yang2013NatNano}. Here it arises without engineering, which indicates that the slow variable is a well-defined state of the crystal, set by composition and pressure and averaged over the volume between the contacts, rather than stochastic defect motion.

The phenomenology reported here invites comparison with the CMR manganites, the best-characterized setting for competing ferromagnetic and antiferromagnetic states, where small magnetic fields change the resistivity by many orders of magnitude. This response is widely attributed to competition between a FM metal and an AFM charge- and orbital-ordered insulator, with nanoscale coexistence of the two near the CMR regime \cite{Dagotto2001PhysRep,Uehara1999Nature,Fath1999Science,Dai2000,Adams2000}, and near-degeneracy of the competing states is a necessary ingredient of this phase-separation picture \cite{Dagotto2001PhysRep}. EuCd$_2$P$_2$ shares the main ingredients. Experiment \cite{Sunko2023PRB,Usachov2024PRB,Kopp2026NPJQM} and our DFT+U calculations (Fig.~6b) place the FM and AFM configurations close in energy; $R(T)$ shows the insulating rise, sharp maximum, and metallic-like drop typical of CMR in both experiment and theory \cite{Dagotto2001PhysRep,Sen2010} (Fig.~2); and the transport is consistent with percolation (Fig.~4). Coexisting regions have not been imaged directly, and transport alone does not establish a real-space phase-separated state.

Hysteresis, slow relaxation, memory, and aging are also established in the manganites. They arise when spin domains and the lattice cannot follow a changing magnetic field across the barrier between competing states \cite{Sievers2019,Levy2002}, and long relaxation times are characteristic of glassy and Griffiths-like regimes in which clusters of polarons dominate transport \cite{Dagotto2001PhysRep,Krivoruchko2016JMMM}. EuCd$_2$P$_2$ departs from this phenomenology in four respects. First, what the crystal retains is a voltage, not only a resistance. Manganite memory, whether set by field, temperature or electrical pulses, is a choice among resistive states~\cite{Levy2002,Sievers2019,Asamitsu1997Nature,Quintero2007}, so the voltage vanishes with the current; here volts remain as the current passes through zero (Fig.~3b). Second, the drive is electrical current at microampere levels, and the current--voltage loops are smooth, symmetric, and reproducible, whereas current-driven switching in manganites, including colossal electroresistance in La$_{1.2}$Sr$_{1.8}$Mn$_2$O$_7$, is abrupt, threshold-like, and attributed to Joule heating of percolative channels at tens of milliamperes \cite{Song2006PRB,Yang2006PRB}. Third, the transport becomes protocol dependent, with AC and DC excitation following distinct $R(T)$ curves at the same pressure, temperature and field (Fig.~2c), which goes beyond the equilibrium analogy with the CMR peak. Fourth, pressure in the manganites changes the bandwidth at nearly fixed on-site repulsion and has mainly been used to track shifts of the equilibrium transition \cite{Baldini2015PNAS,Neumeier1995PRB}; here pressure moves the relaxation time itself across the experimental window, by at least two orders of magnitude, without changing composition. Sub-second dynamics in a stoichiometric crystal also show that strong compositional disorder is not required for slow collective dynamics, consistent with theory showing that competing interactions alone can generate glassy dynamics \cite{Schmalian2000PRL}; the data do not by themselves establish a Griffiths phase or a specific cluster mechanism.

The analogy also has a limit. It accounts for the main resistance anomaly at 30--40~K, but not for the lower-temperature feature at 20--30~K (Fig.~2a), which has no counterpart in the manganites. Several markers of the slow dynamics, including the relaxation-time maximum and the window of negative four-terminal DC voltage, lie in this window, so its origin is a central open question. The manganites thus provide context for competing magnetic states, percolation, hysteresis, and slow dynamics, but EuCd$_2$P$_2$ allows one to follow not only the balance between competing states but how rapidly the system moves between them. A fuller comparison is given in Supplementary Note~5.

Electrothermal effects may influence the driven transport near the steep resistance anomaly, but they do not account for the observations. Joule heating cannot explain why AC and sustained DC excitation access markedly different transport branches, and the measurement circuit cannot produce the observed phase shifts or the opening of the loops at zero current. Moreover, the loop area grows more slowly than the square of the current amplitude (Supplementary Fig.~S8), whereas a loop produced by Joule heating and thermal lag would grow approximately as its fourth power. Neither accounts for the dynamical slowing observed here, an increase of the characteristic relaxation time by at least two orders of magnitude, which distinguishes EuCd$_2$P$_2$ from electrothermally driven switching in VO$_2$ and related Mott systems~\cite{Crunteanu2010STAM,Zimmers2013PRL,McLaughlin2021AQT} (Supplementary Note~1).

The remaining uncertainty is microscopic rather than phenomenological. The present measurements establish pressure-induced slowing and metastable transport, but they do not uniquely determine whether the relaxing entities are magnetic polarons \cite{Kopp2026NPJQM,DeTeresa1997Nature}, correlated clusters \cite{Uehara1999Nature,Mayr2001PRL}, domain-like textures \cite{Fath1999Science}, percolative pathways, or a more spatially homogeneous electronic configuration. Distinguishing among these possibilities will require additional local probes and theoretical treatment of the nonequilibrium dynamics.

Beyond its fundamental interest, the combination of reproducible history-dependent transport, a relaxation time that pressure tunes over at least two orders of magnitude, and magnetic-field control suggests an alternative route to single-material memory, in which the memory would reside in the kinetics of competing correlated states rather than in ionic motion, structural transformation or engineered interfaces~\cite{Tokura2017NatPhys,Waser2007NatMater,Keim2019RMP}. Elements whose state relaxes with a tunable time constant are sought for neuromorphic computing~\cite{Yang2013NatNano}; bringing this regime to ambient conditions, for example through chemical substitution or epitaxial strain in related Eu-based compounds, would be a natural step toward functional materials that do not require complex device fabrication. More broadly, comparable competing-state dynamics may be hidden in other correlated materials because they are too fast for conventional transport; pressure offers a general way to bring them into view.

\section*{Methods}\label{sec:methods}

\subsection*{Synthesis}

Single crystals of EuCd$_2$P$_2$ were grown using a Sn flux method. High-purity Eu, Cd, P, and Sn were mixed in a molar ratio of 1.05:2:2:20, placed in an alumina crucible, and sealed under vacuum in a silica ampule. The ampule was heated to 950~$^\circ$C at a rate of 1~$^\circ$C~min$^{-1}$, held for 36~h, and then cooled to 550~$^\circ$C at 0.1~$^\circ$C~min$^{-1}$. After annealing for 12~h, excess flux was removed by centrifugation.

\subsection*{High-pressure X-ray diffraction}

High-pressure X-ray diffraction (XRD) measurements were performed to probe structural and isostructural phase transitions in EuCd$_2$P$_2$. Multiple experiments were conducted at room temperature at the High Pressure Collaborative Access Team (HPCAT) at the Advanced Photon Source using symmetric diamond anvil cells (DACs) with neon as the pressure-transmitting medium. EuCd$_2$P$_2$ samples were loaded as small crystallites, and the DAC was rotated from $-10^\circ$ to $+10^\circ$ during data collection to improve orientational averaging. All measurements were carried out in angle-dispersive geometry using monochromatic X-rays with a wavelength of $\lambda=0.4133$~\AA. Pressures were determined using ruby fluorescence \cite{dewaele_compression_2008}.

Additional measurements performed using paraffin wax as the pressure-transmitting medium produced similar structural evolution within this pressure range, indicating that the observed behavior is robust against the choice of pressure medium (Supplementary Fig.~S3a).

Two-dimensional diffraction images were integrated using Dioptas, and the unit cell volume at each pressure was extracted by Le Bail fitting using GSAS/EXPGUI. The unit-cell volume evolves smoothly to the upper pressure limit of the experiment with no change in crystallographic symmetry.

\subsection*{High-pressure transport measurements}

All transport measurements were collected in a Quantum Design PPMS DynaCool with the sample loaded in a copper-beryllium Almax PPMS DAC with contacts placed radially around the sample in a van der Pauw configuration (Fig.~1c). For all transport measurements, solid KBr was used as a pressure-transmitting medium to ensure quasi-hydrostatic compression. The sample was cooled slowly ($\sim$1~K/min) to ensure the sample and cell were in thermal equilibrium for all measurements and to eliminate any effects due to thermal lag. Ruby fluorescence was used as a pressure calibrant \cite{dewaele_compression_2008}. Within each loading, all measurements used the same fixed four-terminal contact configuration; because the contact geometry is not ideal, we report resistances rather than resistivities, and absolute values carry a geometric uncertainty of order a factor of two.

For DC transport, the Quantum Design resistivity option was used in constant current drive mode. AC transport measurements were collected using the Quantum Design Electrical Transport Option (ETO) on the same sample, in the same loading and at the same pressure points. AC currents were injected into the sample at constant frequencies, and a lock-in technique was used to demodulate and continuously collect the amplitude and phase angle. All data were collected as functions of temperature, field, and driving current.

I--V sweeps were performed with the Quantum Design ETO in the same four-terminal configuration: a triangle-wave current was applied through two contacts and the voltage across the other two was recorded at each current step. Repeated voltage signals were boxcar averaged together to determine the DC response, with current ramp time and scan number determined by the quoted frequencies. Variable ramp rates are therefore able to probe the slow electronic dynamics and hysteretic effects in the system with timescales on the order of $\tau=1/(2\pi f)$.

\subsection*{Ambient-pressure transport measurements}

Ambient-pressure transport measurements were performed on a separate, larger crystal from the same growth batch, outside the DAC, using the same Quantum Design PPMS Electrical Transport Option. Crystals were mounted using silver paint contacts in a four-probe configuration. AC measurements were performed at frequencies of 1.5~Hz and 177~Hz to probe the frequency dependence of the amplitude and phase of the transport response (Supplementary Note~3). I--V sweeps at multiple frequencies (0.3--97.6~Hz) were performed at selected temperatures to map the onset of frequency-dependent hysteresis at ambient conditions.

\subsection*{Relaxation-time extraction}

The frequency dependence of the hysteresis loop area was analyzed using a Debye-like relaxation model,

\begin{equation}
A(f)=\frac{A_0}{1+\left(f/f_c\right)^{p}}
\label{eq:1}
\end{equation}

where $A(f)$ is the measured hysteresis area at frequency $f$, $A_0$ is the low-frequency limiting area, $f_c$ is the characteristic relaxation frequency, and $p$ is an empirical exponent that describes how rapidly the area is suppressed with increasing frequency. Because the measured loop area passes through a maximum at a few hertz, Eq.~(1) was fitted on the high-frequency side of that maximum. After fitting, the characteristic relaxation time was estimated from

\begin{equation}
\tau=\frac{1}{2\pi f_c}
\label{eq:2}
\end{equation}

An independent estimate of $\tau$ was obtained from the AC phase response using

\begin{equation}
\tau=\frac{\tan\left|\phi\right|}{2\pi f}
\label{eq:3}
\end{equation}

where $\phi$ is the measured phase angle at frequency $f$. This expression follows from a single-relaxation-time (Debye) response, for which

\begin{equation}
\phi=-\arctan\left(2\pi f\tau\right)
\label{eq:4}
\end{equation}

and is therefore valid only for $|\phi|<90^\circ$. Phase angles beyond $-90^\circ$, as observed at 4.5 and 5.1~GPa, lie outside the single-relaxation description and were not used for quantitative $\tau$ extraction (Supplementary Note~4). All $\tau$ values reported in this work derive from these equations within their domain of validity.

\subsection*{First-principles calculations}

Density functional theory (DFT) calculations were performed using the Vienna ab-initio Simulation Package (VASP) version 6.4.2 with the projector-augmented wave (PAW) method to describe the electron-ion interactions \cite{kresse_efficient_1996,kresse_ultrasoft_1999}. All calculations were carried out using a planewave cutoff of 550~eV on a $3\times3\times3$ $\Gamma$-centered $k$-mesh. The Eu 4$f$ 5$s$ 5$p$ 5$d$ 6$s$, Cd 4$d$ 5$s$, and P 3$s$ 3$p$ shells were treated explicitly. The electronic self-consistency threshold was set to $10^{-5}$~eV. The electron-electron interactions were described using the r$^2$SCAN meta-GGA exchange-correlation functional \cite{furness_accurate_2020}. A rotationally invariant Hubbard-$U$ correction \cite{dudarev_electron-energy-loss_1998} of 4.0~eV was applied to the Eu$^{2+}$ $f$-orbitals \cite{pandey_realization_2024}. Bader analysis assigns charges of +1.4 to each Eu ion, +0.5 to each Cd ion, and $-$1.2 to each P ion, irrespective of magnetic configuration. When carrying a formal oxidation state of +2, each Eu$^{2+}$ ion has seven unpaired electrons.

Simulations were performed on $2\times2\times2$ supercells of EuCd$_2$P$_2$ (Fig.~6a, inset). Four possible collinear magnetic orderings were considered at each pressure: A-type antiferromagnetic (A-AFM), C-type antiferromagnetic (C-AFM), G-type antiferromagnetic (G-AFM), and ferromagnetic (FM). Atomic positions, and unit cell shapes and volumes were optimized at each pressure and magnetic configuration with geometry optimization calculations initialized from the experimentally determined crystal structure. The possible magnetic configurations were limited by the size of the supercell employed. Studying more intricate magnetic orderings would require larger supercells. We also neglect possible noncollinear magnetic configurations, such as helical orderings, due to a lack of experimental indication of more complex orderings. With these approximations, the magnetic behavior can be studied using a 3D Ising model with two couplings. Each Eu$^{2+}$ interacts with six in-plane nearest neighbors through $J_\mathrm{in}$ and two out-of-plane nearest neighbors through $J_\mathrm{out}$ (Fig.~6a).

In the A-AFM configuration, all magnetic moments within each Eu$^{2+}$ monolayer are aligned parallel, with the orientations of consecutive monolayers arranged antiparallel to each other. In the C-AFM and G-AFM configurations magnetic moments in each monolayer are antiferromagnetically ordered. These two configurations are distinguished by the orientations of moments in consecutive layers. In C-AFM the magnetic moments of nearest neighbors along the $c$-axis are oriented parallel, forming alternating ferromagnetic chains along the $c$-axis; while in G-AFM the magnetic moments of nearest neighbors along the $c$-axis are oriented antiparallel to each other.

The calculations, performed at 0~K, show that compression systematically influences the relative stabilities of competing magnetic phases. Figure~6b plots the relative enthalpies for each magnetic phase between 0.8~GPa and 14.8~GPa. At hydrostatic pressures of less than 2.0~GPa, the A-AFM configuration has the lowest enthalpy. At 2.0~GPa, a crossover occurs, making the FM configuration the energetic ground state. The C-AFM and G-AFM configurations are over 0.5~meV/atom higher in energy. These two configurations correspond to antiferromagnetic alignment of magnetic moments within the Eu$^{2+}$ monolayers. The dominant magnetic interaction is the in-plane Eu$^{2+}$--Eu$^{2+}$ coupling, while the out-of-plane Eu$^{2+}$--Eu$^{2+}$ interaction provides weaker coupling. Configurations with in-plane ferromagnetic ordering (A-AFM and FM) are lower in energy than configurations with in-plane antiferromagnetic ordering (C-AFM and G-AFM). This can be understood by considering the Eu$^{2+}$--Eu$^{2+}$ distances (Supplementary Table~S2). At 0.8~GPa, the in-plane Eu$^{2+}$--Eu$^{2+}$ distance is 4.33~\AA\ while the out-of-plane distance is 7.15~\AA. The larger out-of-plane separation weakens the magnetic interaction. The out-of-plane interaction may be further weakened due to possible screening by the [CdP]$_2^{2-}$ bilayers.

The crossover from A-AFM to FM is also indicated by the pressure-dependence of the magnetic couplings, which were obtained from the DFT calculations (Fig.~6a). Between 0.8 and 2.0~GPa, $J_\mathrm{out}$ changes sign from negative to positive, resulting in FM becoming the more stable configuration at higher pressures. This phase transition is characterized by two order parameters, $\psi_\mathrm{FM}\propto M_1+M_2$ and $\psi_\mathrm{A\text{-}AFM}\propto M_1-M_2$, where $M_i$ is the average magnetization of the $i$th plane. In a system with two competing order parameters, the phase transition can be first order with both the FM and A-AFM configurations corresponding to local minima in the Ginzburg--Landau theory of free energy. This allows coexistence of the two magnetic configurations.

These calculations do not attempt to model non-equilibrium transport or switching behavior directly. Rather, they demonstrate that hydrostatic pressure tunes EuCd$_2$P$_2$ into a regime of closely competing internal magnetic states, providing a natural context for the experimentally observed sensitivity of electronic transport to weak electrical and magnetic perturbations. Moreover, these calculations are performed using approximate functionals, previously proposed Hubbard-$U$ parameters to account for strong electron correlations, and lattices optimized at zero temperature.

\section*{Data availability}\label{sec:dataavailability}

The data that support the findings of this study are available from the corresponding author upon reasonable request.

\newpage

\begin{figure}
\centering
\includegraphics[width=\textwidth]{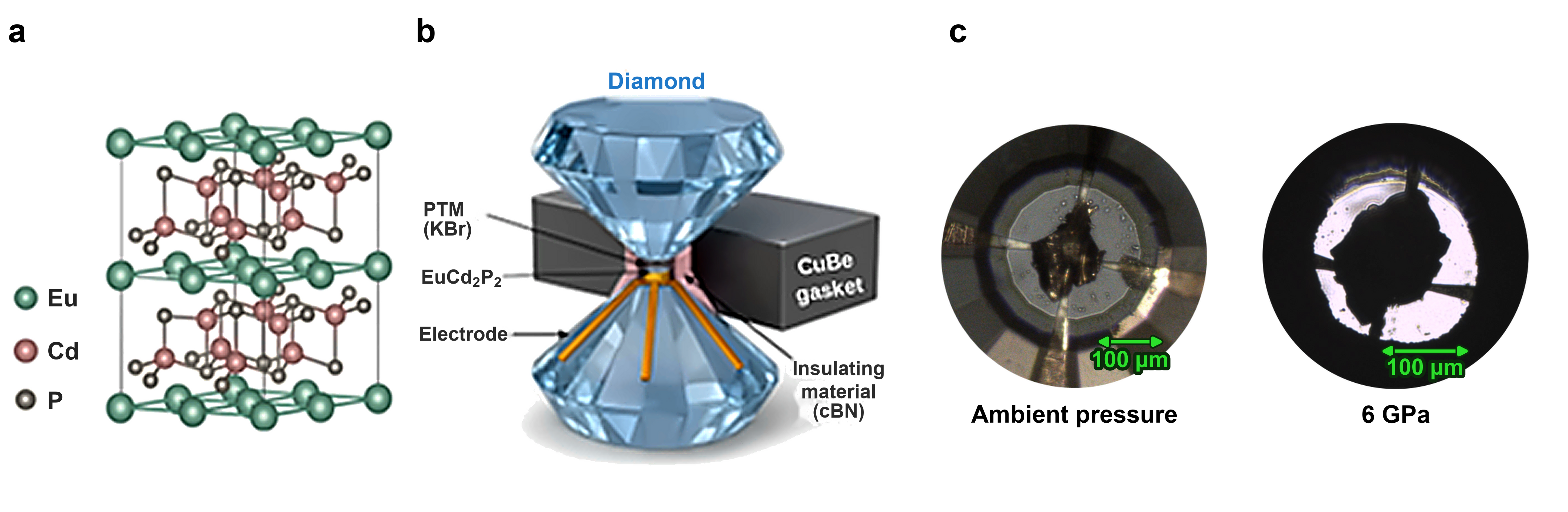}
\caption{
\textbf{Crystal structure of EuCd$_2$P$_2$ and high-pressure transport setup.}
a) Crystal structure of EuCd$_2$P$_2$ (trigonal), shown as two unit cells stacked along $c$. Triangular Eu$^{2+}$ monolayers are separated by [Cd$_2$P$_2$]$^{2-}$ bilayers. Green, Eu; brown, Cd; grey, P.\label{figure1a}
b) Schematic of the diamond anvil cell used for transport measurements. The EuCd$_2$P$_2$ sample sits in a KBr pressure-transmitting medium (PTM) inside a CuBe gasket insulated with cBN; electrodes on the lower anvil contact the sample.\label{figure1b}
c) Optical micrograph of the sample placed in the diamond anvil cell,
with the electrodes arranged radially around the sample in a van der Pauw configuration at ambient pressure and 6 GPa  respectively. Scale bar, 100~$\mu$m.\label{figure1c}
}
\label{Fig:structure_setup}
\end{figure}

\begin{figure}
\centering
\includegraphics[width=\textwidth]{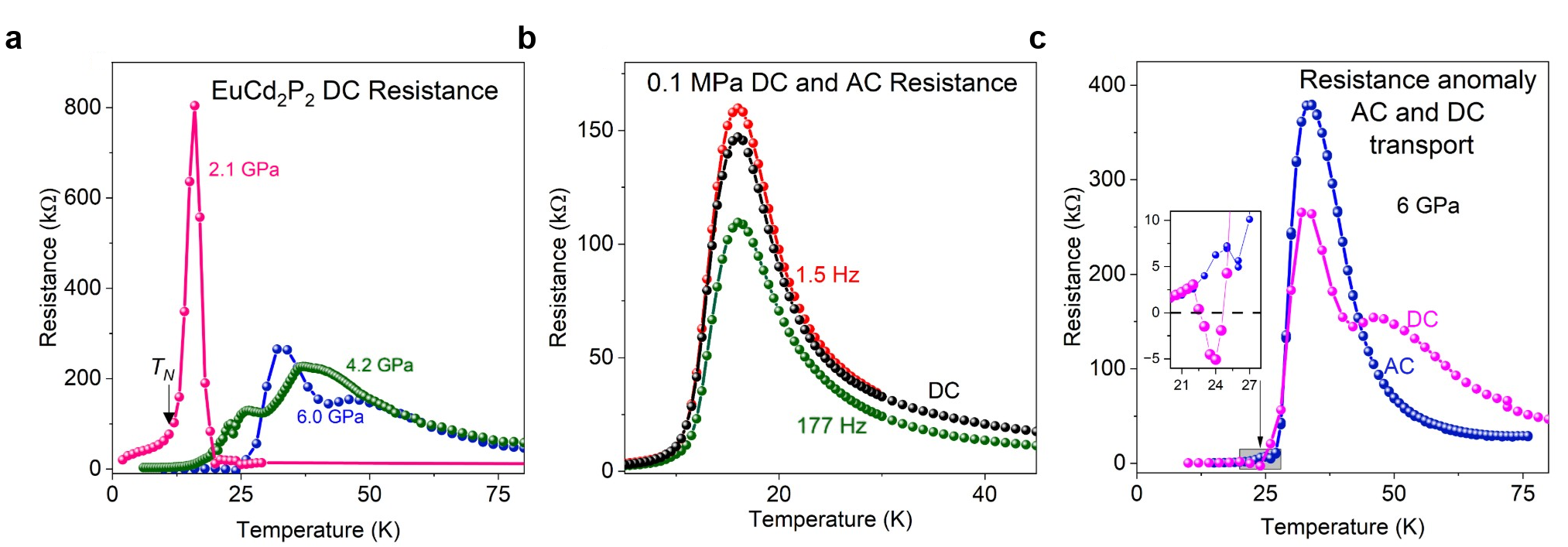}
\caption{
\textbf{Pressure evolution of the resistance anomaly and divergence of AC and DC transport in EuCd$_2$P$_2$.}
a) Temperature-dependent DC resistance ($I=0.5~\mu$A) at 2.1, 4.2 and 6.0~GPa. The arrow marks $T_\mathrm{N}$ at 2.1~GPa. Rather than simply shifting the colossal-magnetoresistance anomaly, pressure broadens and restructures it. \label{figure2a}
b) Comparison of DC (black) and small-signal AC transport ($I_{peak}$ = 0.5$\mu$A) at 1.5~Hz (red) and 177~Hz (green) at ambient pressure (0.1~MPa). The AC and DC responses follow closely similar temperature dependences.\label{figure2b}
c) Comparison of AC (1~Hz, $I_\mathrm{peak}=10~\mu$A; blue) and DC ($I=0.5~\mu$A; magenta) transport at 6~GPa. The AC response shows a single smooth maximum. The DC resistance is lower near the maximum, where DC excitation accesses an additional low-resistance branch, and develops a broad shoulder at higher temperature. Inset: enlargement of the grey-shaded region (21--27~K). Between 22.5 and 24.5~K the four-terminal DC voltage reverses sign; the dashed line marks $R = 0$. Resistances are four-terminal values in k$\Omega$.\label{figure2c}
}
\label{Fig:resistance_AC_DC}
\end{figure}

\begin{figure}
\centering
\includegraphics[width=\textwidth]{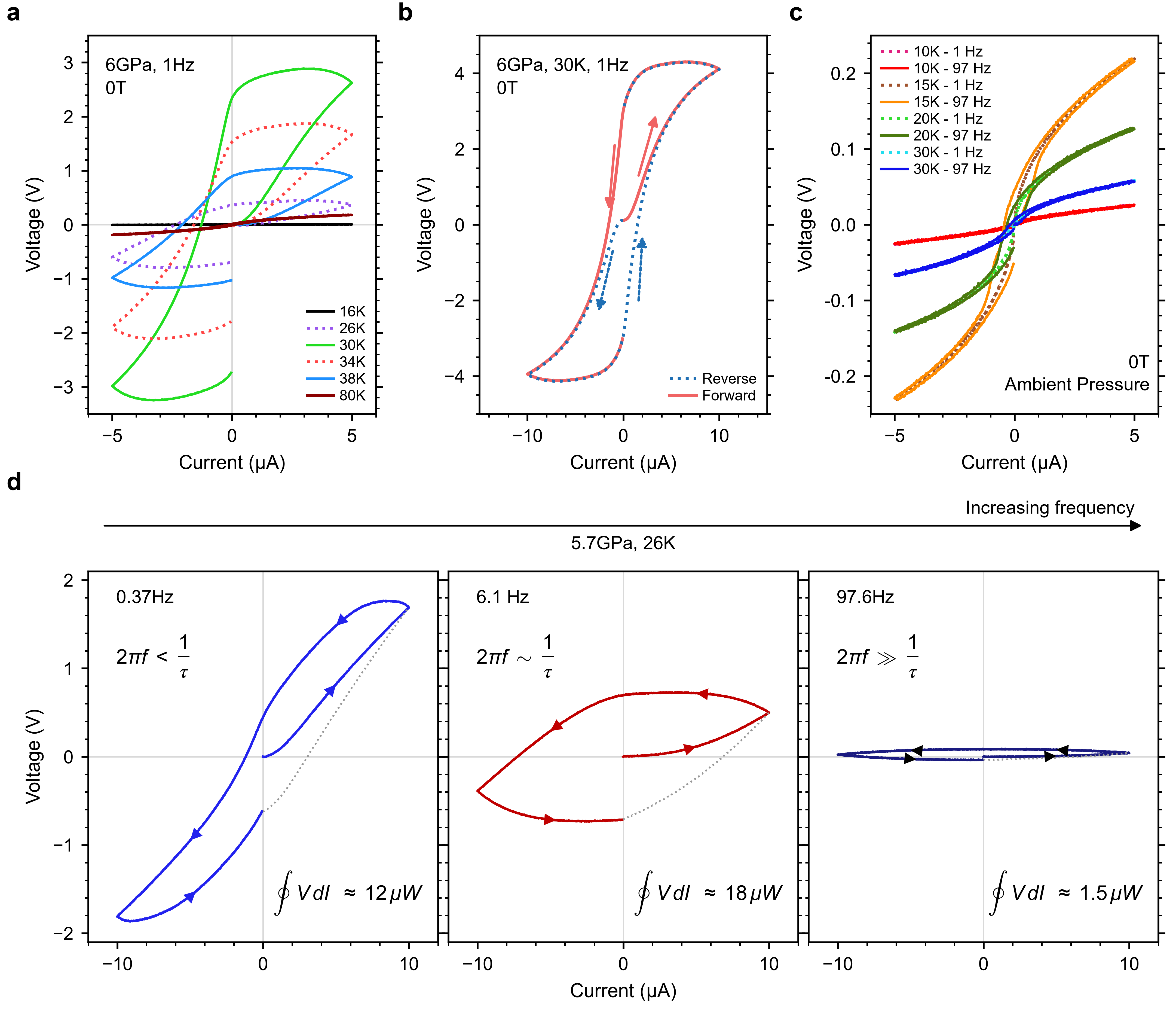}
\caption{
\textbf{Pressure-induced hysteretic current--voltage characteristics and their frequency dependence in EuCd$_2$P$_2$.}
a) Current--voltage characteristics at 6~GPa, 0~T and 1~Hz for temperatures between 16 and 80~K. A pronounced nonlinear, hysteretic response emerges near $\sim$30~K. For clarity, the voltage measured at $I=0$ at the start of each sweep, a constant thermoelectric and contact offset, was subtracted, so all traces start at zero; this does not affect the differential resistance or the hysteresis.\label{figure3a}
b) Forward (solid) and reverse (dotted) current sweeps ($\pm$10~$\mu$A) at 30~K and 6~GPa, starting at $I=0$ toward positive (forward) or negative (reverse) current.
Arrows indicate the sweep direction. After a positive excursion the voltage at $I=0$ is about $+3$~V, and after a negative excursion about $-3$~V, so the retained voltage records the sign of the preceding current; both sweeps settle onto the same loop.\label{figure3b}
c) Current--voltage characteristics at ambient pressure and 0~T at 10--30~K for 1~Hz (dotted) and 97~Hz (solid). At 1~Hz the transport is reversible; the weak loops at 97~Hz are consistent with the stray capacitance of the ambient-pressure measurement circuit (Supplementary Note~3).\label{figure3c}
d) Representative I--V loops ($\pm$10~$\mu$A) at 5.7~GPa and 26~K for increasing excitation frequency (0.37, 6.1 and 97.6~Hz). The loop area $\oint V\,\mathrm{d}I$ is $\approx$12~$\mu$W at 0.37~Hz, $\approx$18~$\mu$W at 6.1~Hz and $\approx$1.5~$\mu$W at 97.6~Hz, directly revealing a finite intrinsic relaxation time. Arrows indicate the sweep direction; grey dotted lines close the loops as a guide to the eye. Loop areas are computed from a single current branch and symmetrized.\label{figure3d}
}
\label{Fig:IV_hysteresis}
\end{figure}

\begin{figure}
\centering
\includegraphics[width=\textwidth]{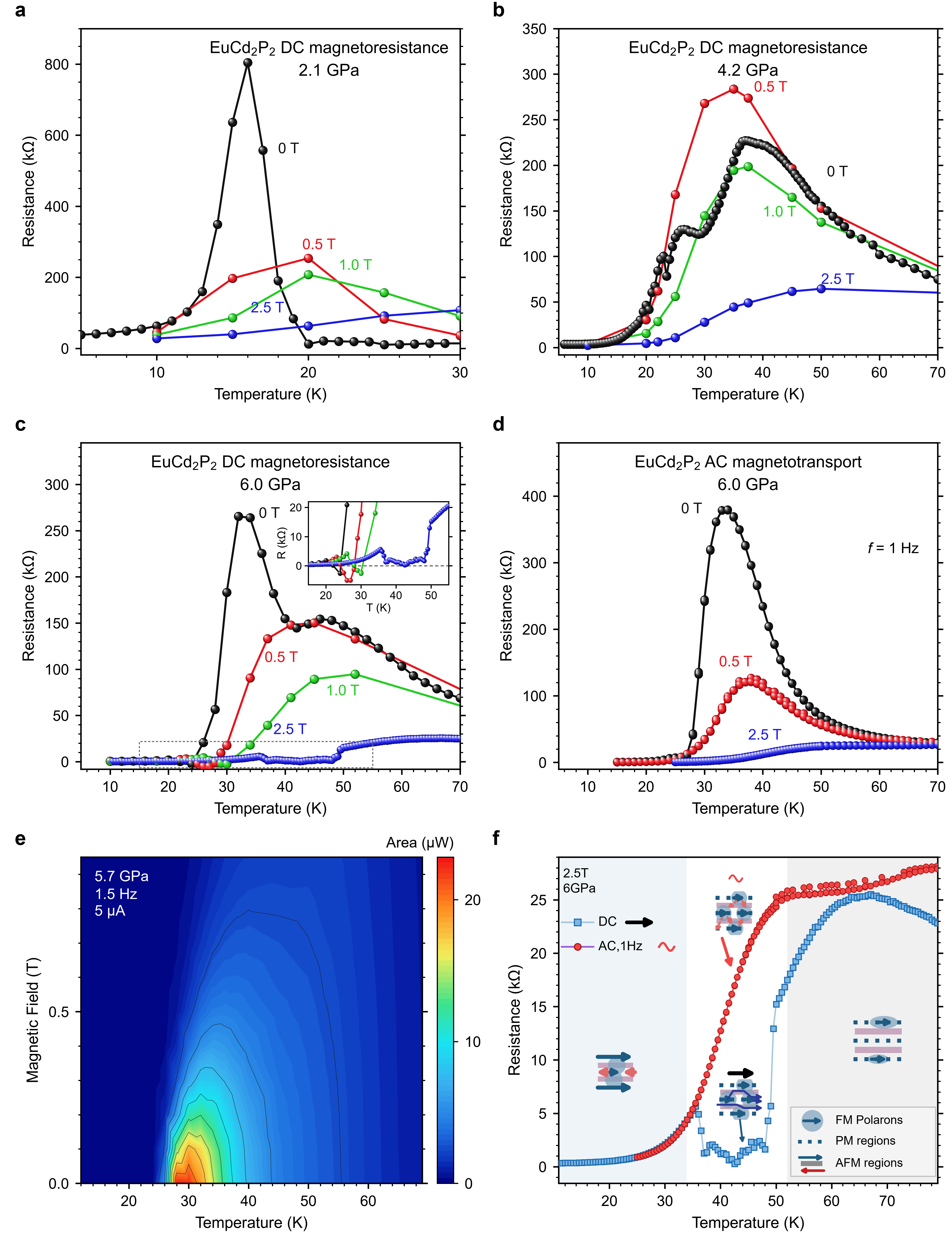}
\caption{
\textbf{Magnetic field and current bias reshape competing transport responses in EuCd$_2$P$_2$ under pressure.}
a--c) Temperature-dependent DC resistance at fixed current (0.5~$\mu$A) at 2.1~GPa (a), 4.2~GPa (b) and 6.0~GPa (c) in magnetic fields up to 2.5~T. At low pressure, a sharp resistive peak is rapidly suppressed by field. At intermediate pressure, field redistributes the resistance between the low- and high-temperature features. At 6~GPa, field stabilizes a distinct higher-temperature branch and suppresses the low-temperature response. Inset in (c): enlargement of the low-resistance region marked by the dashed box. Under DC excitation a low-resistance valley persists at all fields and shifts to higher temperature while broadening with increasing field; at 0--1~T the four-terminal DC voltage reverses sign within the valley. The dashed line marks $R = 0$.\label{figure4a}\label{figure4b}\label{figure4c}
d) AC resistance (1~Hz) at 6.0~GPa in 0, 0.5 and 2.5~T, showing progressive suppression and broadening of the resistive peak with field.\label{figure4d}
e) Temperature--magnetic-field map of the hysteresis loop area, evaluated from I--V curves at 5.7~GPa, 1.5~Hz and 5~$\mu$A. The hysteresis is sharply peaked near 30~K at low field and is rapidly suppressed with increasing field, revealing strong coupling between the nonlinear transport and the magnetic degrees of freedom.\label{figure4e}
f) Comparison of DC (blue squares) and AC (1~Hz, red circles) transport at 6~GPa and 2.5~T. The AC resistance is smooth and single-valued, whereas the DC measurement accesses an additional low-resistance branch, producing a pronounced resistance valley between approximately 35 and 50~K. The shaded regions and schematics illustrate the inferred evolution of the magnetic/electronic texture (key: FM polarons, PM regions, AFM regions); the red sinusoid and black arrow denote the AC and DC probing conditions.\label{figure4f}
}
\label{Fig:magnetotransport}
\end{figure}

\begin{figure}
\centering
\includegraphics[width=\textwidth]{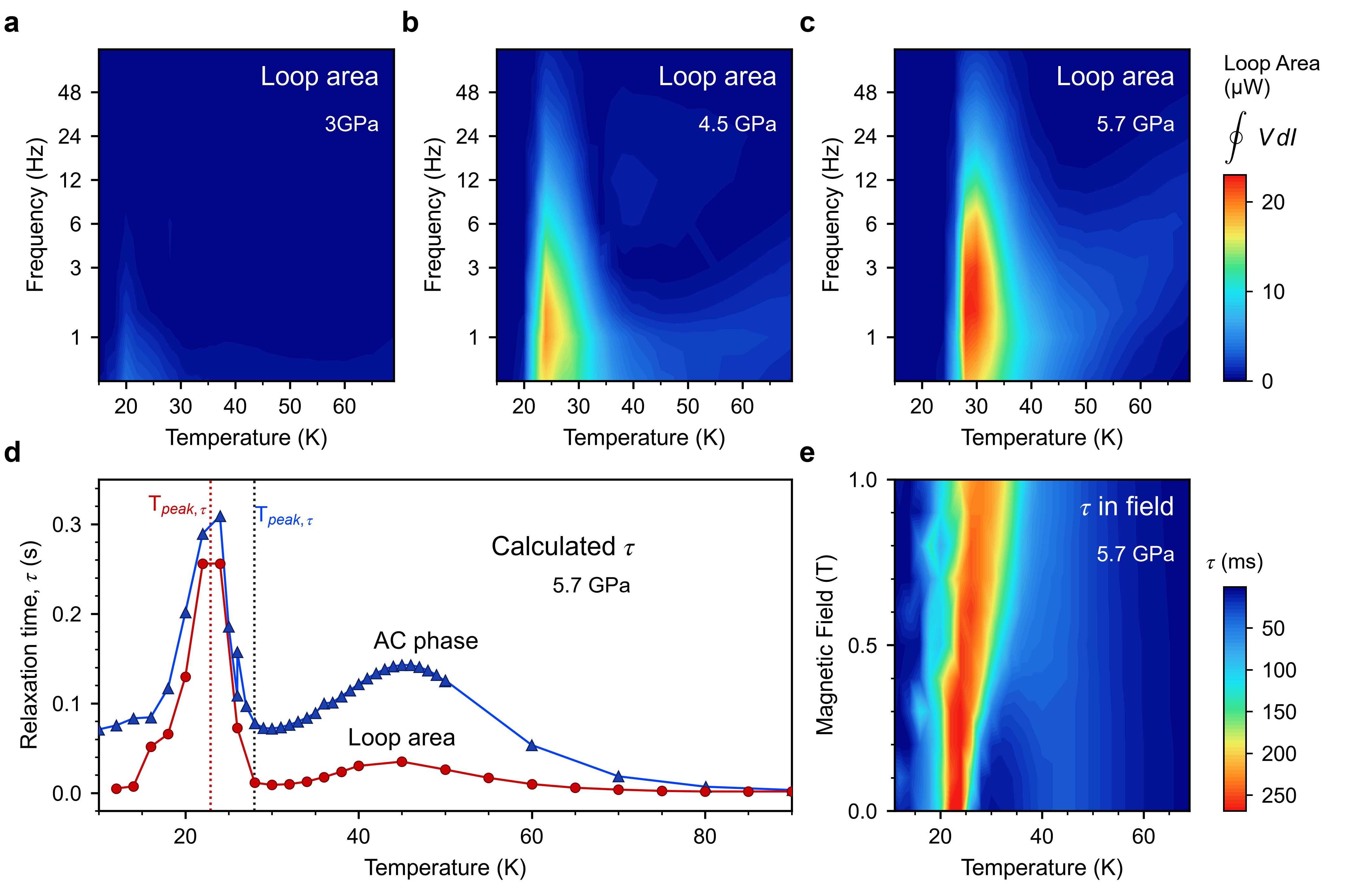}
\caption{
\textbf{Emergent slow dynamics and relaxation time in EuCd$_2$P$_2$ under pressure.}
a--c) Frequency--temperature maps of the hysteresis loop area $\oint V\,\mathrm{d}I$, measured with 5~$\mu$A current sweeps at 3~GPa (a), 4.5~GPa (b) and 5.7~GPa (c), on a common color scale ($\mu$W). With increasing pressure, a sharply defined dynamical regime emerges: maximal hysteresis is confined to a narrow temperature window that strengthens and shifts under compression.\label{figure5a}\label{figure5b}\label{figure5c}
d) Relaxation time $\tau(T)$ at 5.7~GPa, obtained independently from the AC phase (blue triangles; Eq.~3) and from the frequency dependence of the loop area (red circles; Eqs.~1--2). The red dotted line marks the maximum of $\tau$, $T_{\mathrm{peak},\tau}$; the black dotted line marks the resistance maximum, $T_{\mathrm{peak},R}$ (Supplementary Note~1).
In both cases, the maximum in $\tau$ occurs at a lower temperature than the equilibrium resistance peak, showing that the slow dynamics are not governed directly by the equilibrium transport anomaly.\label{figure5d}
e) Relaxation time as a function of temperature and magnetic field at 5.7~GPa, extracted from the frequency dependence of the I--V loop areas. The slow dynamics remain coupled to the magnetic field.\label{figure5e}
}
\label{Fig:slow_dynamics}
\end{figure}

\begin{figure}
\centering
\includegraphics[width=\textwidth]{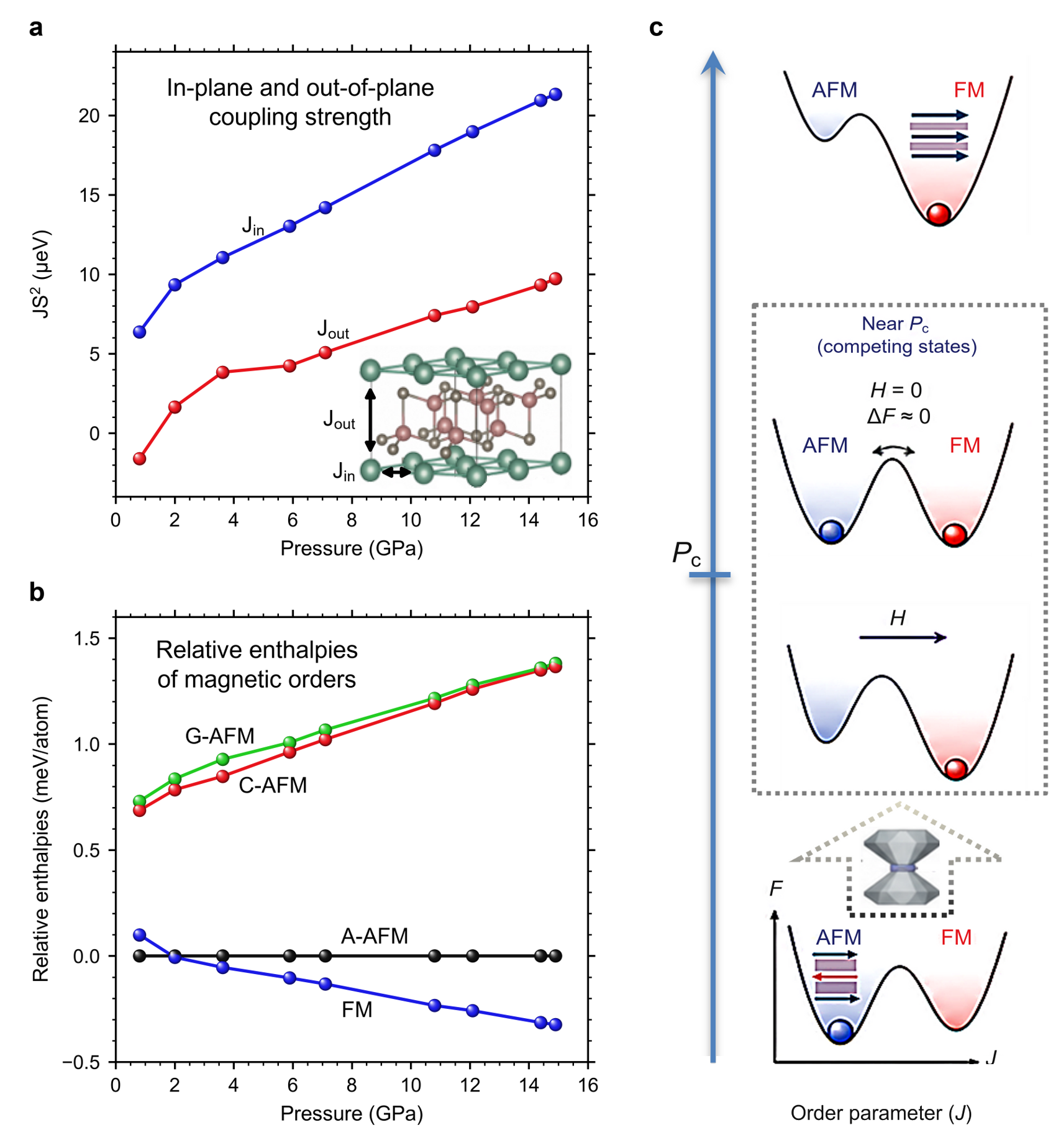}
\caption{
\textbf{Competing magnetic states in EuCd$_2$P$_2$ under pressure.}
a) Density-functional-theory calculations of the in-plane ($J_\mathrm{in}$) and out-of-plane ($J_\mathrm{out}$) Ising couplings between Eu$^{2+}$ ions, plotted as $JS^2$, where $S$ is the average magnitude of the Eu$^{2+}$ moment in units of $\mu_\mathrm{B}$. $J_\mathrm{out}$ changes sign between 0.8 and 2~GPa; positive $J$ favors ferromagnetic alignment. Lines are guides to the eye. Inset: $2\times2\times2$ supercell of EuCd$_2$P$_2$, with $J_\mathrm{in}$ and $J_\mathrm{out}$ indicated schematically.\label{figure6a}
b) Calculated enthalpies of the A-AFM, C-AFM, G-AFM and FM configurations relative to A-AFM. The FM configuration becomes lowest in energy above $\sim$2~GPa, while C-AFM and G-AFM lie more than 0.5~meV/atom higher (see Methods, First-principles calculations).\label{figure6b}
c) Schematic free-energy landscape $F$ versus the order parameter $J$ as pressure increases. At low pressure the AFM minimum is lower. Near $P_\mathrm{c}$ the competing AFM and FM configurations become nearly degenerate ($\Delta F \approx 0$ at $H = 0$), and a magnetic field lowers the free energy of the FM-correlated state, reducing the competition and enabling current-stabilized conducting pathways. Well above $P_\mathrm{c}$ the FM state is favored.\label{figure6c}
}
\label{Fig:DFT_landscape}
\end{figure}

\clearpage
\newpage
\newpage
\newpage

\section*{Acknowledgments}
S.D. thanks Chandra M. Varma and Joseph Orenstein for valuable discussions and insights related to this work and acknowledges James Analytis and his group for their hospitality and stimulating scientific environment during a sabbatical visit at the University of California, Berkeley, including discussions on quantum materials and correlated electronic systems. The authors further acknowledge experimental assistance from Sree Sai Otegi, George Wintriss, and Zoey Brookbanks. This work was supported by the U.S. Department of Energy (DOE), Office of Science, Fusion Energy Sciences, under the award ``High Energy Density Quantum Matter'' (Award No. DE-SC0020340). The experimental research at the University of Utah was also supported by the National Science Foundation, Division of Materials Research, under Award No. 2132692. X-ray diffraction measurements were carried out at HPCAT (Sector 16) of the Advanced Photon Source (APS) at Argonne National Laboratory. HPCAT is supported by the DOE National Nuclear Security Administration (NNSA) Office of Experimental Sciences. Access to beamtime was provided through the Chicago/DOE Alliance Center (CDAC), funded by the DOE-NNSA under Grant No. DE-NA0003975. The APS is a DOE Office of Science User Facility operated by Argonne National Laboratory under Contract No. DE-AC02-06CH11357. The work at Boston College (crystal growth and zero-pressure transport and thermodynamic characterizations) was funded by the U.S. Department of Energy, Office of Basic Energy Sciences, Division of Physical Behavior of Materials under award number DE-SC0023124. DFT calculations were performed at the Center for Computational Research at SUNY Buffalo (\url{http://hdl.handle.net/10477/79221}). E.D. was supported by the U.S. Department of Energy (DOE), Office
of Science, Basic Energy Sciences (BES), Materials Sciences and Engineering Division. This work made use of instruments in the Electron Microscopy Core of UIC's Research Resources Center, and the acquisition of the PPMS was supported by NSF-MRI2320728. Some of the experimental data were acquired using a Physical Property Measurement System funded by the NSF under award number DMR 2319964. L.W.B. acknowledges support from the NSF under award number DMR 2326228.

\section*{Competing interests}
The authors declare no competing interests.

\section*{Author contributions}
S.D. and F.T. conceived and initiated the project. A.G., A.C.M., J.B., J.K.J., M.B., and E.H.T.P. performed transport measurements. E.H.T.P., K.W., A.G., J.B., and W.H. assisted with sample preparation for transport experiments. A.G., A.C.M., J.B., W.H., C.P., and S.D. contributed to transport data analysis.
\\

\noindent A.G., T.B., and W.H. carried out high-pressure X-ray diffraction measurements and analysis. T.B. and W.H. analyzed diffraction data under pressure.
\\

\noindent S.R.B. and M.B.M. grew crystals and performed bulk characterization of samples.
\\

\noindent E.P.S. performed density functional theory calculations and analyzed the results.
\\

\noindent E.D. developed the theoretical framework relating the results to phase competition in colossal-magnetoresistance manganites and wrote the corresponding discussion.
\\

\noindent D.S., C.K.-B., and R.K. assisted with the design and implementation of the high-pressure X-ray diffraction setup and provided beamline expertise at HPCAT.
\\

\noindent L.W.-B., E.Z., F.T., R.J.H., and S.D. supervised different aspects of the project, including high-pressure transport measurements in diamond anvil cells, high-pressure X-ray diffraction experiments and analysis, crystal synthesis and bulk characterization, and theoretical calculations.
\\

\noindent S.D. coordinated the overall project and led manuscript preparation. All authors contributed to interpretation of the results, discussion of the findings, and revision of the manuscript.

\pagebreak

\bibliography{sn-bibliography}

@article{Mao2018RMP,
  author  = {Mao, Ho-Kwang and Chen, Xiao-Jia and Ding, Yang and Li, Bing and Wang, Lin},
  title   = {Solids, liquids, and gases under high pressure},
  journal = {Reviews of Modern Physics},
  volume  = {90},
  pages   = {015007},
  year    = {2018},
  doi     = {10.1103/RevModPhys.90.015007}
}

@article{Dagotto2001PhysRep,
  author  = {Dagotto, Elbio and Hotta, Takashi and Moreo, Adriana},
  title   = {Colossal magnetoresistant materials: the key role of phase separation},
  journal = {Physics Reports},
  volume  = {344},
  pages   = {1--153},
  year    = {2001},
  doi     = {10.1016/S0370-1573(00)00121-6}
}

@article{Salamon2001RMP,
  author  = {Salamon, Myron B. and Jaime, Marcelo},
  title   = {The physics of manganites: Structure and transport},
  journal = {Reviews of Modern Physics},
  volume  = {73},
  pages   = {583--628},
  year    = {2001},
  doi     = {10.1103/RevModPhys.73.583}
}

@article{Dagotto2005Science,
  author  = {Dagotto, Elbio},
  title   = {Complexity in strongly correlated electronic systems},
  journal = {Science},
  volume  = {309},
  pages   = {257--262},
  year    = {2005},
  doi     = {10.1126/science.1107559}
}

@article{Imada1998RMP,
  author  = {Imada, Masatoshi and Fujimori, Atsushi and Tokura, Yoshinori},
  title   = {Metal-insulator transitions},
  journal = {Reviews of Modern Physics},
  volume  = {70},
  pages   = {1039--1263},
  year    = {1998},
  doi     = {10.1103/RevModPhys.70.1039}
}

@article{Ramirez1997JPCM,
  author  = {Ramirez, A. P.},
  title   = {Colossal magnetoresistance},
  journal = {Journal of Physics: Condensed Matter},
  volume  = {9},
  pages   = {8171--8199},
  year    = {1997},
  doi     = {10.1088/0953-8984/9/39/005}
}

@article{Tokura1999JMMM,
  author  = {Tokura, Y. and Tomioka, Y.},
  title   = {Colossal magnetoresistive manganites},
  journal = {Journal of Magnetism and Magnetic Materials},
  volume  = {200},
  pages   = {1--23},
  year    = {1999},
  doi     = {10.1016/S0304-8853(99)00352-2}
}

@article{Waser2007NatMater,
  author  = {Waser, Rainer and Aono, Masakazu},
  title   = {Nanoionics-based resistive switching memories},
  journal = {Nature Materials},
  volume  = {6},
  pages   = {833--840},
  year    = {2007},
  doi     = {10.1038/nmat2023}
}

@article{Yang2013NatNano,
  author  = {Yang, J. Joshua and Strukov, Dmitri B. and Stewart, Duncan R.},
  title   = {Memristive devices for computing},
  journal = {Nature Nanotechnology},
  volume  = {8},
  pages   = {13--24},
  year    = {2013},
  doi     = {10.1038/nnano.2012.240}
}

@article{Mielke2004TDMR,
  author  = {Mielke, Neal and Belgal, Hanmant and Kalastirsky, Ivan and Kalavade, Pranav and Kurtz, Andrew and Meng, Qingru and Righos, Nick and Wu, Jie},
  title   = {Flash {EEPROM} threshold instabilities due to charge trapping during program/erase cycling},
  journal = {IEEE Transactions on Device and Materials Reliability},
  volume  = {4},
  pages   = {335--344},
  year    = {2004},
  doi     = {10.1109/TDMR.2004.836721}
}

@article{Graham2026PRL,
  author        = {Graham, Thomas K. M. and Wang, Yu-Xuan and Renjith Nair, Niranjana and Mosina, Kseniia and Watanabe, Kenji and Taniguchi, Takashi and Sofer, Zden{\v{e}}k and Zhou, Brian B.},
  title         = {A space-charge-limited van der {Waals} spin transistor},
  journal       = {Physical Review Letters},
  year          = {2026},
  eprint        = {2512.03306},
  archivePrefix = {arXiv},
}

@article{Keim2019RMP,
  author  = {Keim, Nathan C. and Paulsen, Joseph D. and Zeravcic, Zorana and Sastry, Srikanth and Nagel, Sidney R.},
  title   = {Memory formation in matter},
  journal = {Reviews of Modern Physics},
  volume  = {91},
  pages   = {035002},
  year    = {2019},
  doi     = {10.1103/RevModPhys.91.035002}
}

@article{Uehara1999Nature,
  author  = {Uehara, M. and Mori, S. and Chen, C. H. and Cheong, S.-W.},
  title   = {Percolative phase separation underlies colossal magnetoresistance in mixed-valent manganites},
  journal = {Nature},
  volume  = {399},
  pages   = {560--563},
  year    = {1999},
  doi     = {10.1038/21142}
}

@article{Fath1999Science,
  author  = {F{\"a}th, M. and Freisem, S. and Menovsky, A. A. and Tomioka, Y. and Aarts, J. and Mydosh, J. A.},
  title   = {Spatially inhomogeneous metal-insulator transition in doped manganites},
  journal = {Science},
  volume  = {285},
  pages   = {1540--1542},
  year    = {1999},
  doi     = {10.1126/science.285.5433.1540}
}

@article{kuwahara1996striction,
  author  = {Kuwahara, H. and Tomioka, Y. and Moritomo, Y. and Asamitsu, A. and Kasai, M. and Kumai, R. and Tokura, Y.},
  title   = {Striction-coupled magnetoresistance in perovskite-type manganese oxides},
  journal = {Science},
  volume  = {272},
  pages   = {80--82},
  year    = {1996},
  doi     = {10.1126/science.272.5258.80}
}

@article{Mayr2001PRL,
  author  = {Mayr, Matthias and Moreo, Adriana and Verg{\'e}s, Jos{\'e} A. and Arispe, Jeanette and Feiguin, Adrian and Dagotto, Elbio},
  title   = {Resistor network approach to the colossal magnetoresistance in manganites},
  journal = {Physical Review Letters},
  volume  = {86},
  pages   = {135--138},
  year    = {2001},
  doi     = {10.1103/PhysRevLett.86.135}
}

@article{Krivoruchko2016JMMM,
  author  = {Krivoruchko, V. N.},
  title   = {The {Griffiths} phase and the metal-insulator transition in substituted manganites (Review Article)},
  journal = {Low Temperature Physics},
  volume  = {40},
  pages   = {586--599},
  year    = {2014},
}

@article{Baldini2015PNAS,
  author  = {Baldini, Maria and Muramatsu, Takaki and Sherafati, Mohammad and Mao, Ho-kwang and Malavasi, Lorenzo and Postorino, Paolo and Satpathy, Sashi and Struzhkin, Viktor V.},
  title   = {Origin of colossal magnetoresistance in {LaMnO$_3$} manganite},
  journal = {Proceedings of the National Academy of Sciences},
  volume  = {112},
  pages   = {10869--10872},
  year    = {2015},
  doi     = {10.1073/pnas.1424866112}
}

@article{Neumeier1995PRB,
  author  = {Neumeier, J. J. and Hundley, M. F. and Thompson, J. D. and Heffner, R. H.},
  title   = {Substantial pressure effects on the electrical resistivity and ferromagnetic transition temperature of {La$_{1-x}$Ca$_x$MnO$_3$}},
  journal = {Physical Review B},
  volume  = {52},
  pages   = {R7006--R7009},
  year    = {1995},
  doi     = {10.1103/PhysRevB.52.R7006}
}

@article{Wang2021AdvMater,
  author  = {Wang, Zhi-Cheng and Rogers, Jared D. and Yao, Xiaohan and Nichols, Renee and Atay, Kemal and Xu, Bochao and Franklin, Jacob and Sochnikov, Ilya and Ros, Philip J. and Tafti, Fazel},
  title   = {Colossal magnetoresistance without mixed valence in a layered phosphide crystal},
  journal = {Advanced Materials},
  volume  = {33},
  pages   = {2005755},
  year    = {2021},
  doi     = {10.1002/adma.202005755}
}

@article{Usachov2024PRB,
  author  = {Usachov, Dmitry Yu. and Krebber, Sarah and Bokai, Kirill A. and Tarasov, Artem V. and Kopp, Marvin and Garg, Charu and Virovets, Alexander and M{\"u}ller, Jens and Mende, Max and Poelchen, Georg and Vyalikh, Denis V. and Krellner, Cornelius and Kliemt, Kristin},
  title   = {Magnetism, heat capacity, and electronic structure of {EuCd$_2$P$_2$} in view of its colossal magnetoresistance},
  journal = {Physical Review B},
  volume  = {109},
  pages   = {104421},
  year    = {2024},
  doi     = {10.1103/PhysRevB.109.104421}
}

@article{Zhang2023PRB,
  author  = {Zhang, Huali and Du, Feng and Zheng, Xiaoying and others},
  title   = {Electronic band reconstruction across the insulator-metal transition in colossally magnetoresistive {EuCd$_2$P$_2$}},
  journal = {Physical Review B},
  volume  = {108},
  pages   = {L241115},
  year    = {2023},
  doi     = {10.1103/PhysRevB.108.L241115}
}

@article{Homes2023PRB,
  author  = {Homes, C. C. and Wang, Z.-C. and Fruhling, K. and Tafti, F.},
  title   = {Optical properties and carrier localization in the layered phosphide {EuCd$_2$P$_2$}},
  journal = {Physical Review B},
  volume  = {107},
  pages   = {045106},
  year    = {2023},
  doi     = {10.1103/PhysRevB.107.045106}
}

@article{Kopp2026NPJQM,
  author  = {Kopp, Marvin and Garg, Charu and Krebber, Sarah and Kliemt, Kristin and Krellner, Cornelius and Balguri, Sudhaman and Mahendru, Mira and Tafti, Fazel and Breeze, T. L. and Bentley, N. P. and Pratt, F. L. and Hicken, T. J. and Luetkens, H. and Krieger, J. A. and Blundell, S. J. and Lancaster, T. and Ale Crivillero, M. V. and Wirth, S. and M{\"u}ller, Jens},
  title   = {Robust magnetic polaron percolation in the antiferromagnetic {CMR} system {EuCd$_2$P$_2$}},
  journal = {npj Quantum Materials},
  volume  = {11},
  pages   = {22},
  year    = {2026},
  doi     = {10.1038/s41535-026-00859-7}
}

@article{Grafenhorst2026arXiv,
  author  = {Grafenhorst, Judith and Krebber, Sarah and Kliemt, Kristin and Krellner, Cornelius and Hassinger, Elena and Stockert, Ulrike},
  title   = {Giant thermopower changes related to the resistivity maximum and colossal magnetoresistance in {EuCd$_2$P$_2$}},
  journal = {Physical Review Letters},
  year    = {2026},
  doi     = {10.1103/95x8-3wtb},
}

@article{Chen2024PRB,
  author  = {Chen, Xiyu and Wang, Ziwen and Zhou, Zhiyu and Yang, Wuzhang and Liu, Yi and Lu, Jia-Yi and Ren, Zhi and Cao, Guang-Han and Tafti, Fazel and Dong, Shuai and Wang, Zhi-Cheng},
  title   = {Manipulating magnetism and transport properties of {EuCd$_2$P$_2$} with a low carrier concentration},
  journal = {Physical Review B},
  volume  = {109},
  pages   = {224428},
  year    = {2024},
  doi     = {10.1103/PhysRevB.109.224428}
}

@article{Vaskivskyi2016NatCommun,
  author  = {Vaskivskyi, Igor and Mihailovic, Ian A. and Brazovskii, Serguei and Gospodaric, Jan and Mertelj, Tomaz and Svetin, Damjan and Sutar, Petra and Mihailovic, Dragan},
  title   = {Fast electronic resistance switching involving hidden charge density wave states},
  journal = {Nature Communications},
  volume  = {7},
  pages   = {11442},
  year    = {2016},
  doi     = {10.1038/ncomms11442}
}

@article{kagawa2013charge,
  author  = {Kagawa, F. and Sato, T. and Miyagawa, K. and Kanoda, K. and Tokura, Y. and Kobayashi, K. and Kumai, R. and Murakami, Y.},
  title   = {Charge-cluster glass in an organic conductor},
  journal = {Nature Physics},
  volume  = {9},
  pages   = {419--422},
  year    = {2013},
  doi     = {10.1038/nphys2642}
}

@article{Wu2001PRL,
  author  = {Wu, T. and Ogale, S. B. and Garrison, J. E. and Nagaraj, B. and Biswas, Amlan and Chen, Z. and Greene, R. L. and Ramesh, R. and Venkatesan, T. and Millis, A. J.},
  title   = {Electroresistance and electronic phase separation in mixed-valent manganites},
  journal = {Physical Review Letters},
  volume  = {86},
  pages   = {5998--6001},
  year    = {2001},
  doi     = {10.1103/PhysRevLett.86.5998}
}

@article{Yang2006PRB,
  author  = {Yang, R. F. and Sun, Y. and Ma, X. and Tang, Y. K. and Li, Q. A. and Cheng, Z. H.},
  title   = {Colossal electroresistance and low-field colossal magnetoresistance in the single-crystal bilayered manganite {La$_{1.2}$Sr$_{1.8}$Mn$_2$O$_7$}},
  journal = {Physical Review B},
  volume  = {73},
  pages   = {092404},
  year    = {2006},
  doi     = {10.1103/PhysRevB.73.092404}
}

@article{Dai2000,
  author  = {Dai, Pengcheng and Fernandez-Baca, J. A. and Wakabayashi, N. and Plummer, E. W. and Tomioka, Y. and Tokura, Y.},
  title   = {Short-range polaron correlations in the ferromagnetic {La$_{1-x}$Ca$_x$MnO$_3$}},
  journal = {Physical Review Letters},
  volume  = {85},
  pages   = {2553--2556},
  year    = {2000},
  doi     = {10.1103/PhysRevLett.85.2553}
}

@article{Adams2000,
  author  = {Adams, C. P. and Lynn, J. W. and Mukovskii, Y. M. and Arsenov, A. A. and Shulyatev, D. A.},
  title   = {Charge ordering and polaron formation in the magnetoresistive oxide {La$_{0.7}$Ca$_{0.3}$MnO$_3$}},
  journal = {Physical Review Letters},
  volume  = {85},
  pages   = {3954--3957},
  year    = {2000},
  doi     = {10.1103/PhysRevLett.85.3954}
}

@article{Sen2010,
  author  = {Sen, Cengiz and Alvarez, Gonzalo and Dagotto, Elbio},
  title   = {First order colossal magnetoresistance transitions in the two-orbital model for manganites},
  journal = {Physical Review Letters},
  volume  = {105},
  pages   = {097203},
  year    = {2010},
  doi     = {10.1103/PhysRevLett.105.097203}
}

@article{Sievers2019,
  author  = {Sievers, Bernardo and Quintero, Mariano and Sacanell, Joaqu{\'i}n},
  title   = {Thermal cycling memory in phase separated manganites},
  journal = {Materials Today: Proceedings},
  volume  = {14},
  pages   = {84--87},
  year    = {2019},
}

@article{Levy2002,
  author  = {Levy, P. and Parisi, F. and Granja, L. and Indelicato, E. and Polla, G.},
  title   = {Novel dynamical effects and persistent memory in phase separated manganites},
  journal = {Physical Review Letters},
  volume  = {89},
  pages   = {137001},
  year    = {2002},
  doi     = {10.1103/PhysRevLett.89.137001}
}

@article{Quintero2007,
  author  = {Quintero, M. and Levy, P. and Leyva, A. G. and Rozenberg, M. J.},
  title   = {Mechanism of electric-pulse-induced resistance switching in manganites},
  journal = {Physical Review Letters},
  volume  = {98},
  pages   = {116601},
  year    = {2007},
  doi     = {10.1103/PhysRevLett.98.116601}
}

@article{Schmalian2000PRL,
  author  = {Schmalian, J{\"o}rg and Wolynes, Peter G.},
  title   = {Stripe glasses: Self-generated randomness in a uniformly frustrated system},
  journal = {Physical Review Letters},
  volume  = {85},
  pages   = {836--839},
  year    = {2000},
  doi     = {10.1103/PhysRevLett.85.836}
}

@article{McLaughlin2021AQT,
  author  = {McLaughlin, Nathan J. and Kalcheim, Yoav and Suceava, Albert and Wang, Hailong and Schuller, Ivan K. and Du, Chunhui Rita},
  title   = {Quantum sensing of insulator-to-metal transitions in a {Mott} insulator},
  journal = {Advanced Quantum Technologies},
  volume  = {4},
  pages   = {2000142},
  year    = {2021},
  doi     = {10.1002/qute.202000142}
}

@article{DeTeresa1997Nature,
  author  = {De Teresa, J. M. and Ibarra, M. R. and Algarabel, P. A. and Ritter, C. and Marquina, C. and Blasco, J. and Garc{\'i}a, J. and del Moral, A. and Arnold, Z.},
  title   = {Evidence for magnetic polarons in the magnetoresistive perovskites},
  journal = {Nature},
  volume  = {386},
  pages   = {256--259},
  year    = {1997},
  doi     = {10.1038/386256a0}
}

@article{Tokura2017NatPhys,
  author  = {Tokura, Yoshinori and Kawasaki, Masashi and Nagaosa, Naoto},
  title   = {Emergent functions of quantum materials},
  journal = {Nature Physics},
  volume  = {13},
  pages   = {1056--1068},
  year    = {2017},
  doi     = {10.1038/nphys4274}
}

@article{dewaele_compression_2008,
  author  = {Dewaele, Agn{\`e}s and Torrent, Marc and Loubeyre, Paul and Mezouar, Mohamed},
  title   = {Compression curves of transition metals in the {Mbar} range: Experiments and projector augmented-wave calculations},
  journal = {Physical Review B},
  volume  = {78},
  pages   = {104102},
  year    = {2008},
  doi     = {10.1103/PhysRevB.78.104102}
}

@article{kresse_efficient_1996,
  author  = {Kresse, G. and Furthm{\"u}ller, J.},
  title   = {Efficient iterative schemes for ab initio total-energy calculations using a plane-wave basis set},
  journal = {Physical Review B},
  volume  = {54},
  pages   = {11169--11186},
  year    = {1996},
  doi     = {10.1103/PhysRevB.54.11169}
}

@article{kresse_ultrasoft_1999,
  author  = {Kresse, G. and Joubert, D.},
  title   = {From ultrasoft pseudopotentials to the projector augmented-wave method},
  journal = {Physical Review B},
  volume  = {59},
  pages   = {1758--1775},
  year    = {1999},
  doi     = {10.1103/PhysRevB.59.1758}
}

@article{furness_accurate_2020,
  author  = {Furness, James W. and Kaplan, Aaron D. and Ning, Jinliang and Perdew, John P. and Sun, Jianwei},
  title   = {Accurate and numerically efficient {r$^2$SCAN} meta-generalized gradient approximation},
  journal = {The Journal of Physical Chemistry Letters},
  volume  = {11},
  pages   = {8208--8215},
  year    = {2020},
  doi     = {10.1021/acs.jpclett.0c02405}
}

@article{dudarev_electron-energy-loss_1998,
  author  = {Dudarev, S. L. and Botton, G. A. and Savrasov, S. Y. and Humphreys, C. J. and Sutton, A. P.},
  title   = {Electron-energy-loss spectra and the structural stability of nickel oxide: An {LSDA+U} study},
  journal = {Physical Review B},
  volume  = {57},
  pages   = {1505--1509},
  year    = {1998},
  doi     = {10.1103/PhysRevB.57.1505}
}

@article{pandey_realization_2024,
  author  = {Pandey, Pragati and Wang, Xiaojuan and Gupta, Himanshu and Smith, Patrick W. and Lapsheva, Ekaterina and Carroll, Patrick J. and Bacon, Alexandra M. and Booth, Corwin H. and Minasian, Stefan G. and Autschbach, Jochen and Zurek, Eva and Schelter, Eric J.},
  title   = {Realization of organocerium-based fullerene molecular materials showing {Mott} insulator-type behavior},
  journal = {ACS Applied Materials \& Interfaces},
  volume  = {16},
  pages   = {17857--17869},
  year    = {2024},
  doi     = {10.1021/acsami.3c18766}
}

@article{Sunko2023PRB,
  author  = {Sunko, V. and Sun, Y. and Vranas, M. and Homes, C. C. and Lee, C. and Donoway, E. and Wang, Z.-C. and Balguri, S. and Mahendru, M. B. and Ruiz, A. and Gunn, B. and Basak, R. and Blanco-Canosa, S. and Schierle, E. and Weschke, E. and Tafti, F. and Frano, A. and Orenstein, J.},
  title   = {Spin-carrier coupling induced ferromagnetism and giant resistivity peak in {EuCd$_2$P$_2$}},
  journal = {Physical Review B},
  volume  = {107},
  pages   = {144404},
  year    = {2023},
  doi     = {10.1103/PhysRevB.107.144404}
}

@article{Gati2021PRB,
  author  = {Gati, Elena and Bud'ko, Sergey L. and Wang, Lin-Lin and Valadkhani, Adrian and Gupta, Ritu and Kuthanazhi, Brinda and Xiang, Li and Wilde, John M. and Sapkota, Aashish and Guguchia, Zurab and Khasanov, Rustem and Valent{\'i}, Roser and Canfield, Paul C.},
  title   = {Pressure-induced ferromagnetism in the topological semimetal {EuCd$_2$As$_2$}},
  journal = {Physical Review B},
  volume  = {104},
  pages   = {155124},
  year    = {2021},
  doi     = {10.1103/PhysRevB.104.155124}
}

@article{Song2006PRB,
  author  = {Song, Hui and Tokunaga, Masashi and Imamori, Satoshi and Tokunaga, Yuka and Tamegai, Tsuyoshi},
  title   = {Multivalued memory effects in electronic phase-change manganites controlled by {Joule} heating},
  journal = {Physical Review B},
  volume  = {74},
  pages   = {052404},
  year    = {2006},
  doi     = {10.1103/PhysRevB.74.052404}
}

@article{Zhao2014Materials,
  author  = {Zhao, Chun and Zhao, Ce Zhou and Taylor, Stephen and Chalker, Paul R.},
  title   = {Review on non-volatile memory with high-k dielectrics: Flash for generation beyond 32 nm},
  journal = {Materials},
  volume  = {7},
  pages   = {5117--5145},
  year    = {2014},
  doi     = {10.3390/ma7075117}
}

@book{Ielmini2016Wiley,
  editor    = {Ielmini, Daniele and Waser, Rainer},
  title     = {Resistive Switching: From Fundamentals of Nanoionic Redox Processes to Memristive Device Applications},
  publisher = {Wiley-VCH},
  address   = {Weinheim},
  year      = {2016},
  doi       = {10.1002/9783527680870}
}

@article{Fleming1986PRB,
  author  = {Fleming, R. M. and Schneemeyer, L. F.},
  title   = {Observation of a pulse-duration memory effect in {K$_{0.30}$MoO$_3$}},
  journal = {Physical Review B},
  volume  = {33},
  pages   = {2930},
  year    = {1986},
  doi     = {10.1103/PhysRevB.33.2930}
}

@article{Valov2013NatCommun,
  author  = {Valov, I. and Linn, E. and Tappertzhofen, S. and Schmelzer, S. and van den Hurk, J. and Lentz, F. and Waser, R.},
  title   = {Nanobatteries in redox-based resistive switches require extension of memristor theory},
  journal = {Nature Communications},
  volume  = {4},
  pages   = {1771},
  year    = {2013},
  doi     = {10.1038/ncomms2784}
}

@article{Sun2020MTA,
  author  = {Sun, B. and Xiao, M. and Zhou, G. and Ren, Z. and Zhou, Y. N. and Wu, Y. A.},
  title   = {Non--zero-crossing current-voltage hysteresis behavior in memristive system},
  journal = {Materials Today Advances},
  volume  = {6},
  pages   = {100056},
  year    = {2020},
  doi     = {10.1016/j.mtadv.2020.100056}
}

@article{Asamitsu1997Nature,
  author  = {Asamitsu, A. and Tomioka, Y. and Kuwahara, H. and Tokura, Y.},
  title   = {Current switching of resistive states in magnetoresistive manganites},
  journal = {Nature},
  volume  = {388},
  pages   = {50--52},
  year    = {1997},
  doi     = {10.1038/40363}
}

@article{Zimmers2013PRL,
  author  = {Zimmers, A. and Aigouy, L. and Mortier, M. and Sharoni, A. and Wang, Siming and West, K. G. and Ramirez, J. G. and Schuller, Ivan K.},
  title   = {Role of thermal heating on the voltage induced insulator-metal transition in {VO$_2$}},
  journal = {Physical Review Letters},
  volume  = {110},
  pages   = {056601},
  year    = {2013},
  doi     = {10.1103/PhysRevLett.110.056601}
}

@article{Zafar2003JAP,
  author  = {Zafar, Sufi and Callegari, Alessandro and Gusev, Evgeni and Fischetti, Massimo V.},
  title   = {Charge trapping related threshold voltage instabilities in high permittivity gate dielectric stacks},
  journal = {Journal of Applied Physics},
  volume  = {93},
  number  = {11},
  pages   = {9298--9303},
  year    = {2003}
}

@article{Crunteanu2010STAM,
  author  = {Crunteanu, Aurelian and Givernaud, Julien and Leroy, Jonathan and Mardivirin, David and Champeaux, Corinne and Orlianges, Jean-Christophe and Catherinot, Alain and Blondy, Pierre},
  title   = {Voltage- and current-activated metal--insulator transition in {VO$_2$}-based electrical switches: a lifetime operation analysis},
  journal = {Science and Technology of Advanced Materials},
  volume  = {11},
  number  = {6},
  pages   = {065002},
  year    = {2010},
  doi     = {10.1088/1468-6996/11/6/065002}
}

\end{document}


\renewcommand{\figurename}{Fig.}
\renewcommand{\thefigure}{S\arabic{figure}}
\setcounter{figure}{0}
\renewcommand{\tablename}{Table} 
\renewcommand{\thetable}{S\arabic{table}}
\setcounter{table}{0}
\renewcommand{\theequation}{S\arabic{equation}}
\setcounter{equation}{0}

\title[Article Title]{Pressure-induced intrinsic electrical memory in the magnetic semimetal EuCd$_2$P$_2$ -- Supplementary Information}


\author[1]{\fnm{Anukriti} \sur{Ghimire}}\email{u1373596@utah.edu}

\author[2]{\fnm{Alexander C.} \sur{Mark}}\email{amark5@uic.edu}
\equalcont{These authors contributed equally to this work.}

\author[1]{\fnm{Can} \sur{Bakir}}\email{john.bakir@utah.edu}
\equalcont{These authors contributed equally to this work.}

\author[3]{\fnm{Ethan P.} \sur{Shapera}}\email{es31412718@gmail.com}

\author[4]{\fnm{Jacob Kjeldahl} \sur{Jensen}}\email{jacobkjeldahl.jensen@utah.edu}

\author[5]{\fnm{Sudhaman R.} \sur{Balguri}}\email{balguri@bc.edu}

\author[5]{\fnm{Mira B.} \sur{Mahendru}}\email{mahendru@bc.edu}

\author[1]{\fnm{Tushar} \sur{Bhowmick}}\email{tushardu33@gmail.com}

\author[6]{\fnm{Eduardo H. T.} \sur{Poldi}}\email{poldi@anl.gov}

\author[2]{\fnm{Kui} \sur{Wang}}\email{kuiwang2@uic.edu}

\author[1]{\fnm{Audrey} \sur{Glende}}\email{audreyglende@gmail.com}

\author[1]{\fnm{Willis} \sur{Holle}}\email{willis.holle@utah.edu}

\author[1]{\fnm{Mason} \sur{Burden}}\email{burden@stanford.edu}

\author[1]{\fnm{Connor} \sur{Poggemann}}\email{connor.poggemann@utah.edu}

\author[2]{\fnm{Ravhi} \sur{Kumar}}\email{ravhi@uic.edu}

\author[7]{\fnm{Curtis} \sur{Kenney-Benson}}\email{curtkb@anl.gov}

\author[7]{\fnm{Dean} \sur{Smith}}\email{deansmith@anl.gov}

\author[4]{\fnm{Luisa} \sur{Whittaker-Brooks}}\email{luisa.whittaker@utah.edu}

\author[8,9]{\fnm{Elbio} \sur{Dagotto}}\email{edagotto@utk.edu}

\author[3]{\fnm{Eva} \sur{Zurek}}\email{ezurek@buffalo.edu}

\author[5]{\fnm{Fazel} \sur{Tafti}}\email{fazel.tafti@bc.edu}

\author[6,10]{\fnm{Russell J.} \sur{Hemley}}\email{rhemley@uic.edu}

\author*[1]{\fnm{Shanti} \sur{Deemyad}}\email{shanti.deemyad@utah.edu}

\affil*[1]{\orgdiv{Department of Physics and Astronomy}, \orgname{University of Utah}, \orgaddress{\city{Salt Lake City}, \state{UT}, \postcode{84112} \country{USA}}}

\affil[2]{\orgdiv{Department of Physics,} \orgname{University of Illinois Chicago}, \orgaddress{\city{Chicago}, \state{IL}, \postcode{60607} \country{USA}}}

\affil[3]{\orgdiv{Department of Chemistry}, \orgname{University at Buffalo, SUNY}, \orgaddress{\city{Buffalo}, \state{NY}, \postcode{14260} \country{USA}}}

\affil[4]{\orgdiv{Department of Chemistry}, \orgname{University of Utah}, \orgaddress{\city{Salt Lake City}, \state{UT}, \postcode{84112} \country{USA}}}

\affil[5]{\orgdiv{Department of Physics}, \orgname{Boston College}, \orgaddress{\city{Chestnut Hill}, \state{MA},  \postcode{02467}, \country{USA}}}
\affil[6]{\orgdiv{Materials Science Division}, \orgname{Argonne National Laboratory}, \city{Lemont}, \state{IL}, \postcode{60439}, \country{USA}}
\affil[7]{\orgdiv{High Pressure Collaborative Access Team, X-ray Science Division}, \orgname{Argonne National Laboratory}, \city{Lemont},\state{IL},  \postcode{60439},  \country{USA}}

\affil[8]{\orgdiv{Department of Physics and Astronomy}, \orgname{University of Tennessee}, \orgaddress{\city{Knoxville}, \state{TN}, \postcode{37996}, \country{USA}}}

\affil[9]{\orgdiv{Materials Science and Technology Division}, \orgname{Oak Ridge National Laboratory}, \orgaddress{\city{Oak Ridge}, \state{TN}, \postcode{37831}, \country{USA}}}

\affil[10]{\orgdiv{Departments of Physics, Chemistry, and Earth and Environmental Sciences}, \orgname{University of Illinois Chicago}, \city{Chicago},\state{IL},  \postcode{60607},  \country{USA}}


\maketitle

\section*{Contents}
 
\begin{itemize}
\item Supplementary Note 1: Evidence for intrinsic dynamical transport beyond electrothermal effects
\item Supplementary Note 2: Connection between DFT results and the pressure evolution of the experimental transport response
\item Supplementary Note 3: Ambient-pressure precursors and pressure evolution of the characteristic relaxation time
\item Supplementary Note 4: Lock-in phase beyond $-90^\circ$ at 4.5 and 5.1~GPa
\item Supplementary Note 5: Comparison with colossal-magnetoresistance manganites
\item Supplementary Figs.~S1--S10
\item Supplementary Tables~S1--S2
\end{itemize}

\section*{Supplementary Note 1: Evidence for intrinsic dynamical transport beyond electrothermal effects}

The nonlinear and hysteretic transport observed in EuCd$_2$P$_2$ develops in the same temperature range where the resistance is strongly temperature dependent. In this regime, electrical, magnetic, and thermal responses are naturally coupled through the underlying $R(T)$: Joule heating scales with $I^2R$, magnetoresistance modifies both $R$ and the associated dissipated power, and thermal lag is expected to be most pronounced where $R(T)$ is large and $dR/dT$ is steep. As a result, several aspects of the data---including the temperature range of the effect, its magnetic-field dependence, and the magnitude of the dissipated power---can appear qualitatively consistent with an electrothermal response. While thermal effects may contribute to the overall response near the resistive anomaly, several key observations indicate that they do not account for the full phenomenology.
 
The most direct of these is the finite voltage that remains at zero applied current. The $I$--$V$ loops at 6~GPa and 1~Hz cross $I=0$ at $\pm 2.7$~V, with the sign determined by the preceding current excursion (main text, Fig.~3a,b). A purely resistive response, irrespective of its magnitude, nonlinearity, or history dependence,
cannot sustain a finite voltage at zero current. Explaining this voltage through the measurement circuit would require a shunt capacitance of $\sim 0.4~\mu$F, about an order of magnitude above the upper bound on the DAC circuit derived below.

A conventional thermoelectric origin is also highly unlikely. Taking the giant thermopower reported of EuCd$_2$P$_2$ near its resistivity maximum \cite{Grafenhorst2026arXiv}, of the order of several mV \, K$^{-1}$, as a representative scale, generating a thermovoltage of 2.7~V would require a temperature difference of approximately 675~K for an effective Seebeck coefficient of 4~mV \, K $^{-1}$. Even allowing for substantial pressure-induced enhancement of the thermopower, the required temperature gradient would be exceptionally large given the excitation currents and the thermal environment of the sample. Moreover, the reported giant thermopower anomaly is confined to a narrow temperature interval, making its extrapolation over hundreds of kelvin physically unjustified. Although a Joule-heating-induced thermovoltage is even in current in a symmetric thermal response and therefore cannot explain the observed sign reversal, Peltier heating is odd in current and could, in principle, produce a sign-reversing thermovoltage through thermal relaxation. Nevertheless, the magnitude of the observed residual voltage strongly disfavors either conventional thermoelectric mechanism as its dominant origin.
 
A second key observation is the strong protocol dependence of
the transport. AC (1~Hz, 10~$\mu$A peak) and DC (0.5~$\mu$A)
measurements yield qualitatively different $R(T)$ responses
at the same nominal pressure, temperature, and magnetic field
(main text, Figs.~2c and 4d,f). At 6~GPa, the AC response
exhibits a smooth resistance peak, whereas the DC response
develops a distinct low-resistance branch and additional
higher-temperature features with no apparent counterparts
in the AC data. Thus, the difference between the two responses
is not simply a change in the magnitude of the resistance,
but a qualitative reorganization of the transport profile.
Furthermore, the quasi-static DC measurements show that
increasing the current suppresses the resistance (Fig.~S5),
whereas the substantially larger AC excitation produces a
higher resistance near the resistive anomaly. This trend is
opposite to that expected from a simple monotonic self-heating
mechanism. Taken together, the emergence of additional
transport branches under sustained excitation and the
opposite current dependence of the AC and DC responses
suggest that the two excitation protocols access distinct
configurations of the system, rather than merely producing
different degrees of self-heating.
 
The dynamical nature of the hysteresis is further revealed by its dependence on the drive frequency. At fixed current amplitude, the loop area is largest at sub-hertz to hertz frequencies and collapses at 97.6~Hz (Fig.~S2b; main text, Figs.~3d and 5a--c). Loops recorded at the same sweep rate with different amplifier gains coincide wherever the amplifier is not saturated (Fig.~S4), so the effect is not set by the gain. This behavior indicates the presence of a finite internal relaxation timescale significantly larger than any temporal artifacts introduced by the measurement setup.
 
Importantly, this rate dependence appears only under swept (triangle-wave) drive. In contrast, DC $R(I)$ measurements probe the quasi-static response of the system and show little dependence on current ramp rate, with nearly identical curves obtained for different sweep speeds and for ramp-up and ramp-down directions. These measurements exhibit a smooth and reversible suppression of resistance with increasing current up to $\sim$100~$\mu$A (Fig.~S5), indicating that the steady-state response is largely insensitive to the measurement timescale. The contrast between weak rate dependence in quasi-static measurements and strong rate dependence under dynamic drive demonstrates that the hysteresis arises from a timescale-dependent process that is not accessed in steady-state measurements.
 
The dissipated power provides an additional constraint on this behavior. Even if the entire DC suppression in Fig.~S5 is attributed to self-heating, the resistance at 35~K falls by only $\sim$10\% at 16~$\mu$A, where $I^2R\approx50$~$\mu$W, and by a factor of $\sim$4 only at 75--100~$\mu$A ($\sim$0.3--0.6~mW). The I--V hysteresis measurements at 1--5~$\mu$A dissipate at most $\sim$15~$\mu$W, and the 1~Hz AC measurements (10~$\mu$A peak) about 20~$\mu$W near the resistance maximum, so self-heating changes the resistance by at most a few percent, far less than the difference between the branches of the loops.

 The absence of significant heating in the quasi-static regime, together with the strong rate dependence observed only under dynamic drive, indicates that Joule heating alone cannot account for the hysteretic response at low current.
 
The characteristic relaxation time extracted from both the frequency dependence of the I--V hysteresis and the AC phase response provides further insight into this dynamical behavior. In both cases, the relaxation time exhibits a well-defined maximum that is systematically displaced to temperatures below the peak in the equilibrium resistance. This separation is observed across pressures (e.g., $\sim$26~K vs $\sim$34~K at 6~GPa, and $\sim$22--24~K vs $\sim$28--29~K at 5.7~GPa). In a simple thermal scenario, the strongest response would be expected near the resistive maximum, where dissipated power is largest. The observed offset therefore suggests that the dominant timescale is not governed solely by thermal equilibration near the resistance peak, but instead reflects a distinct dynamical process.
 
Consistent with this, the magnitude of the hysteresis and the relaxation time exhibit different temperature dependences. While the loop area is largest near the resistive anomaly (Figs.~S2b and S7), the relaxation time reaches its maximum at significantly lower temperature. This decoupling shows that the amplitude of the nonlinear response and the underlying dynamical timescale are controlled by related but distinct physics. In a purely thermal model, both quantities would be expected to track the same region of maximal dissipation; their separation instead indicates that the slow dynamics arise from an intrinsic instability rather than directly from Joule heating.
 
The current dependence of the hysteresis provides an additional constraint. For a linear response with a delay, the loop area scales as $I^2$, so the ratio of loop areas measured at 5~$\mu$A and 1~$\mu$A would be 25; for Joule heating with thermal lag, the delayed voltage $I\,(dR/dT)\,\Delta T$, with $\Delta T\propto I^2R$, scales as $I^3$ and the loop area as $I^4$, giving 625. The measured ratio is 9--23 (Fig.~S8), below both values: the hysteresis grows more slowly than the square of the current, opposite to the superquadratic growth expected from heating. The ratio is also non-monotonic in temperature, rising steeply on the low-temperature side of the resistive peak, which indicates that the nonlinear response reflects a temperature-dependent dynamical susceptibility.
 
Further constraints come from DC $R(I)$ measurements. These show that substantial suppression of resistance requires currents of tens of microamperes, whereas the hysteretic I--V response occurs at much smaller currents of order 1--5~$\mu$A. This mismatch in current scale indicates that the hysteresis cannot be explained solely as a monotonic consequence of Joule heating. Moreover, AC measurements performed at a larger current amplitude (10~$\mu$A peak) than the DC measurements (0.5~$\mu$A) do not show the same suppression of resistance, providing an additional inconsistency with a purely thermal origin.
 
In addition, the thermal environment of the sample makes large Joule-heating effects unlikely. The crystal sits on the lower diamond anvil, which has very high thermal conductivity (on the order of $10^3$~W\,m$^{-1}$\,K$^{-1}$ at low temperatures), and is connected through metallic electrodes that provide additional thermal pathways. Given the small sample size (tens of microns) and strong thermal coupling to the surroundings, achieving large local temperature increases under microampere currents would require unrealistically weak thermal coupling or highly localized heating.
 
The high-pressure response also cannot arise from stray capacitance in the DAC measurement circuit. At 4.5~GPa and 150--300~K, where no anomaly is present, the phase remains below $0.25^\circ$ at resistances up to 16~k$\Omega$, which bounds any shunt capacitance of that circuit to a few tens of nanofarads at most (a noise-limited bound). Near the transport anomaly, by contrast, the phase reaches tens of degrees at 1~Hz---$-17^\circ$ at 80~K and 29~k$\Omega$ at 4.5~GPa, and about $-60^\circ$ at 6~GPa---which would require shunt capacitances of order 1~$\mu$F. Moreover, at 4.5~GPa the phase at 80~K ($-17.1^\circ$, 29.1~k$\Omega$) is 2.6 times that at 95~K ($-6.6^\circ$, 28.3~k$\Omega$), although the resistances are nearly equal, which a capacitive contribution cannot produce. Finally, the $\pm$2.7~V opening of the loops at zero current (above) would require a shunt capacitance of $\sim$0.4~$\mu$F, and the loop area peaks at sub-hertz to hertz frequencies and collapses at 97.6~Hz, whereas any fixed measurement delay can only make loops grow with frequency.
 
Finally, the form of the hysteresis itself provides an additional constraint. The I--V loops are smooth, continuous, and highly reproducible over repeated cycles, with negligible cycle-to-cycle variation (Fig.~S2a). This behavior contrasts with previously reported nonlinear transport in phase-separated manganites such as La$_{1-x}$Ca$_x$MnO$_3$ and La$_{1.2}$Sr$_{1.8}$Mn$_2$O$_7$ \cite{Wu2001PRL,Yang2006PRB} and in resistive-switching systems \cite{Waser2007NatMater,Yang2013NatNano}, where hysteresis is often irregular, discontinuous, or strongly history dependent, reflecting filamentary conduction \cite{Ielmini2016Wiley} or spatial inhomogeneity.
 
It also differs from electrothermal hysteresis arising from Joule heating and thermal feedback, as reported for example in VO$_2$ and related systems \cite{Zimmers2013PRL,McLaughlin2021AQT}, where loop shapes are typically asymmetric, distorted, or exhibit threshold-like switching due to the interplay between heating and phase transitions. In contrast, the loops observed here remain smooth and symmetric, with a well-defined frequency dependence and negligible drift over repeated cycles.
 
The absence of abrupt switching, together with the high reproducibility of the loops, indicates a collective, reproducible response of the electronic state rather than stochastic, filamentary, or purely thermal processes.
 
These observations together show that while thermal effects may modulate the response near the resistive anomaly, they do not account for the protocol dependence of the transport, the presence of a well-defined dynamical timescale, the displacement of the relaxation-time maximum relative to the resistive peak, or the decoupling between hysteresis magnitude and relaxation time, and that the measurement circuit cannot produce the observed phase and loop opening. The data are therefore most consistent with a driven electronic instability with slow intrinsic dynamics, to which thermal effects are secondary.
 
\section*{Supplementary Note 2: Connection between DFT results and the pressure evolution of the experimental transport response}
 
While our zero-temperature DFT calculations predict an enthalpy crossover between the A-AFM and FM magnetic configurations near $\sim$2~GPa, the experimental onset of non-equilibrium transport hysteresis occurs at higher pressures, above $\sim$4.5~GPa. Such offsets are expected when comparing a simplified zero-temperature magnetic model with finite-temperature transport measurements governed by kinetics and metastability.
 
Within DFT, pressure brings the A-AFM and FM configurations through an enthalpy crossing near 2~GPa, accompanied by a reversal of the interlayer exchange interaction $J_\mathrm{out}$; above the crossing the two remain within $\sim$0.1~meV per atom up to $\sim$6~GPa. The calculations therefore identify a microscopic ingredient of the pressure response: pressure tunes the balance between antiferromagnetic and ferromagnetic interlayer coupling, creating a regime of near-degenerate magnetic configurations. The precise crossover pressure is not expected to coincide exactly with experiment. The present description maps collinear magnetic DFT energetics onto a simplified Ising-like model in which Eu$^{2+}$--Eu$^{2+}$ moments are treated as collinear fixed spins with nearest-neighbor interactions. This approach captures the dominant magnetic competition, but neglects longer-range exchange, non-collinear spin textures, and finite-temperature magnetic fluctuations, all of which may influence the quantitative transition pressure.
 
At finite experimental temperatures (10--30~K), where the anomalous transport response is strongest, thermal fluctuations and magnetic entropy further reshape the free-energy landscape. As a result, larger applied pressures may be required experimentally to stabilize competing magnetic configurations against relaxation and permit metastable transport behavior to persist on experimentally accessible timescales. Small systematic offsets between nominal DAC pressure and the effective pressure experienced by the sample may also contribute modest uncertainty.
 
The experimentally observed threshold near $\sim$4.5~GPa is therefore not necessarily inconsistent with the DFT crossover; it may instead mark the pressure at which the underlying magnetic competition becomes sufficiently robust to generate long-lived non-equilibrium transport signatures. More broadly, the DFT calculations are not intended to predict the exact dynamic threshold pressure, but to identify the likely microscopic origin of the pressure response: a pressure-induced evolution of magnetic exchange interactions that brings multiple magnetic configurations into near energetic competition.
 
\section*{Supplementary Note 3: Ambient-pressure precursors and pressure evolution of the characteristic relaxation time}
 
The ambient-pressure measurements are consistent with the frequency-dependent nonlinear dynamics observed under compression evolving from a weak response already present before pressure is applied. This note presents the ambient-pressure evidence and compares the characteristic timescales at ambient pressure and under compression. The ambient-pressure data were obtained on a separate, larger crystal from the same growth batch, measured outside the DAC.
 
\textbf{Frequency-dependent $R(T)$ at ambient pressure.} 
At 5~$\mu$A, the resistance measured at 177~Hz is lower than at 1.5~Hz by a nearly temperature-independent factor: $R_{177}/R_{1.5}\approx0.78$ at 5--8~K and 30--80~K, and $\approx0.73$ at the resistance maximum (Fig.~S9a). We attribute the temperature-independent part to the measurement and do not use the amplitude to infer dynamics.
 
\textbf{Phase angle at ambient pressure.} At the resistance maximum, the phase reaches $-14.3^\circ$ (0.5~$\mu$A) and $-4.4^\circ$ (5~$\mu$A) at 177~Hz, and about $-0.1^\circ$ at 1.5~Hz (Fig.~S10a). Most of this signal arises from the stray capacitance of the ambient-pressure measurement circuit (leads, connectors, and instrument input). Above 18~K, the 1.5~Hz phase is proportional to the resistance, $\phi\approx-1.0\times10^{-6}\,R(\Omega)$ degrees with a scatter of 0.005$^\circ$, corresponding to a shunt capacitance of $\approx$1.9~nF, which also reproduces the 177~Hz phase at the resistance maximum at both currents.
 
On the low-temperature side of the maximum, however, the phase exceeds this baseline, by $-0.12^\circ$ at 12~K, more than twenty times the scatter. A comparison that requires no model of the measurement circuit confirms this excess. If only the circuit contributed, points of equal resistance on the two sides of the maximum would have equal phase. Within a single temperature sweep, however, the phase on the low-temperature side is several times larger: at 1.5~Hz, $-0.144^\circ$ at 13.0~K versus $-0.031^\circ$ at 19.3~K, both at 33.7~k$\Omega$; at 177~Hz, up to 3.5 times larger (Fig.~S10b,c).
 
The excess does not change sign above the maximum, as an electrothermal contribution proportional to $dR/dT$ would. Between 1.5 and 177~Hz it grows by only a factor of $\sim$9, compared with a factor of 118 in frequency, indicating a characteristic timescale of a few milliseconds carried by a small fraction ($\sim$5--10\%) of the response. Its maximum near 12~K lies just above the N\'eel temperature, so critical slowing down near the magnetic ordering may also contribute.
 
\textbf{Frequency-dependent I--V hysteresis at ambient pressure.} I--V sweeps at ambient pressure measured across a wide frequency range (0.3--97.6~Hz) at 15 and 25~K are shown in Fig.~S10d,e. At 15~K, near the resistance peak, the I--V loops are essentially closed and frequency-independent between 0.3 and 6~Hz. Above approximately 25~Hz, the loops begin to open, and their area continues to increase up to 97.6~Hz, the highest frequency accessible in the experiment; a similar frequency dependence is observed at 25~K. The loop opening at 97.6~Hz corresponds to a voltage delay of $\sim$150~$\mu$s, comparable to the few hundred microseconds expected from the $\approx$1.9~nF stray capacitance across the low-current differential resistance near the maximum, so these high-frequency loops are consistent with the measurement circuit and are not used as evidence of intrinsic dynamics. Their absence at low frequency shows that the dominant ambient-pressure response relaxes faster than $\sim$1~ms.
 
Crucially, this behavior is opposite to that observed under pressure, where the largest loops occur at sub-hertz to hertz frequencies and collapse at higher frequency. The appearance of large low-frequency hysteresis under compression, where none is resolved at ambient pressure, provides direct evidence for pronounced dynamical slowing.
 
\textbf{DC reversibility at ambient pressure.} DC resistance measured during warming and cooling at ambient pressure shows excellent agreement at all current amplitudes (0.5, 5, and 50~$\mu$A), with no detectable thermal hysteresis (Fig.~S9b). This reversibility contrasts with the strongly protocol-dependent, hysteretic transport observed under pressure above $\sim$4.5~GPa, suggesting that the free-energy barriers between competing configurations become large enough to produce kinetic freezing on laboratory timescales only under compression.
 
\textbf{Field dependence at ambient pressure.} I--V characteristics at 15~K under different applied magnetic fields at ambient pressure show that the nonlinear response is suppressed at fields of $\sim$0.5--1~T (Fig.~S9c). Magnetic field likewise suppresses the hysteretic response under pressure (main text, Fig.~4e; Fig.~S2c), consistent with a common magnetic origin of the nonlinear transport across the pressure range.
 
\textbf{Pressure evolution of $\tau$.} Combining the ambient-pressure data with the high-pressure relaxation-time extractions:
 
\begin{itemize}
\item \textbf{Ambient pressure:} The dominant response relaxes faster than $\sim$1~ms; no hysteresis is resolved at low frequency. A weak component ($\sim$5--10\% of the response) with a timescale of a few milliseconds is resolved in the phase on the low-temperature side of the resistance maximum.
\item \textbf{3~GPa:} No significant hysteresis is resolved in the 0.3--48~Hz window (main text, Fig.~5a); $\tau$ remains below the experimental window and is not extracted.
\item \textbf{4.5~GPa:} Hysteretic I--V loops emerge in a well-defined window near 22--27~K, and the frequency dependence of the loop area permits Debye extraction of $\tau$, reaching $\sim$0.3~s (Fig.~S2d). The AC phase passes smoothly beyond $-90^\circ$ near 39--50~K (Supplementary Note~4).
\item \textbf{5.7~GPa:} $\tau$ reaches $\sim$0.3~s, from both the loop-area analysis and the AC phase response (main text, Fig.~5d), comparable to the value at 4.5~GPa.
\end{itemize}
 
The characteristic dynamics thus shift from the millisecond scale at ambient pressure, where only a weak delayed component is resolved, into the sub-hertz-to-hertz regime under compression, where the slow response dominates and the relaxation time reaches approximately 0.3~s. Relative to the upper bound of $\sim$1~ms on the dominant ambient-pressure response, this is a slowing of at least two orders of magnitude. Whether the ambient component and the high-pressure dynamics arise from the same process cannot be established from transport alone; the evolution is consistent with pressure modifying the competing-state landscape in a way that increases the characteristic relaxation timescale.
 
\section*{Supplementary Note 4: Lock-in phase beyond $-90^\circ$ at 4.5 and 5.1~GPa}

At 4.5 and 5.1~GPa, the lock-in phase of the AC response passes beyond $-90^\circ$ within restricted temperature intervals (Fig.~S1d), so that the in-phase component of the measured impedance becomes negative while the voltage amplitude remains finite. At 4.5~GPa (1~Hz, 10~$\mu$A), the phase evolves smoothly and continuously, reaching approximately $-108^\circ$ near 43--44~K, with a negative in-phase component over 39--50~K. At 5.1~GPa, the behavior becomes discrete: between 15 and 25~K the phase jumps repeatedly between approximately $-30^\circ$ and $-155^\circ$, with corresponding in-phase excursions of order $\pm10$~k$\Omega$. At 5.7--6~GPa, the phase reaches approximately $-60^\circ$ (Fig.~S1c) and remains within the single-relaxation description used for $\tau$ extraction.
 
Several observations indicate that these excursions reflect the sample response rather than a measurement artifact. They are confined to specific temperature windows at each pressure, outside of which the phase is smooth and small; and they evolve systematically with pressure, from smooth at 4.5~GPa to discrete at 5.1~GPa. An inductive pickup would produce a positive phase shift, opposite in sign to that observed, and the DAC measurement circuit cannot produce phase shifts of this size (Supplementary Note~1).
 
Because a phase beyond $-90^\circ$ lies outside a single-relaxation (Debye) description, we do not use these data for quantitative $\tau$ extraction, and we do not interpret the negative in-phase component as a negative static resistance. In a four-terminal geometry, a redistribution of current within an inhomogeneous sample can also reverse the sign of the measured voltage; such a contribution would still originate in the sample. We treat the excursions as signatures of a strongly delayed, nonstationary response of the kind expected when the relaxation time becomes comparable to or longer than the drive period.
 
\section*{Supplementary Note 5: Comparison with colossal-magnetoresistance manganites}
 
The CMR manganites are the most thoroughly studied materials with competing ferromagnetic (FM) and antiferromagnetic (AFM) states, and they share several properties with EuCd$_2$P$_2$. EuCd$_2$P$_2$ is itself a CMR material, but without mixed valence \cite{Wang2021AdvMater}; its ambient-pressure CMR has been associated with magnetic-polaron percolation in an antiferromagnetic background \cite{Kopp2026NPJQM}. The comparison below is phenomenological rather than a one-to-one microscopic correspondence.

\textbf{Competing states and near-degeneracy.} In CMR manganites, small magnetic fields (small in natural electronic units) produce nonlinear responses in which the resistivity can change by up to ten orders of magnitude (for a review, see Ref.~\cite{Dagotto2001PhysRep}). It is widely accepted that these responses originate from strong competition between a FM metallic state and an AFM charge- and orbital-ordered insulating state \cite{Dagotto2001PhysRep}. In La$_{1-x}$Ca$_x$MnO$_3$, neutron scattering and other probes reveal coexisting nanoscale clusters of both states where CMR occurs \cite{Uehara1999Nature,Fath1999Science,Dai2000,Adams2000}. In the phase-separation theory of CMR \cite{Dagotto2001PhysRep}, near-degeneracy of the competing states is a necessary condition. For EuCd$_2$P$_2$ there is likewise experimental \cite{Usachov2024PRB,Kopp2026NPJQM} and DFT+U (main text, Fig.~6b) evidence that the FM and AFM states are very close in energy. The difference is how it is reached: in the manganites by hole doping, which also introduces the disorder thought to stabilize phase coexistence; in EuCd$_2$P$_2$ by compressing a stoichiometric crystal, which in our calculations drives the interlayer exchange through a sign change. Percolation is often associated with CMR, and the transport of EuCd$_2$P$_2$ is consistent with it (main text, Fig.~4), but coexisting regions have not been imaged here as they have in the manganites \cite{Uehara1999Nature,Fath1999Science}.
 
\textbf{Resistivity profile.} The temperature dependence of the resistance in main-text Fig.~2a--c closely resembles that of CMR materials, both experimentally (see literature cited in Ref.~\cite{Dagotto2001PhysRep}) and theoretically \cite{Mayr2001PRL,Sen2010}: on cooling, $R$ first behaves in an insulating manner, reaches a sharp maximum, and then decreases in a metallic-like manner. This suggests coexistence or competition of FM- and AFM-correlated regions, and DFT+U indeed finds the two nearly degenerate at the pressures where the peak is enhanced, although transport alone does not establish a real-space phase-separated state. Under pressure the profile also acquires a feature with no counterpart in the equilibrium CMR peak: AC and sustained DC measurements yield distinct $R(T)$ curves at the same pressure, temperature and field (main text, Fig.~2c), whereas at ambient pressure they nearly coincide (main text, Fig.~2b).
 
\textbf{Pressure as a tuning parameter.} In the CMR context, temperature and magnetic field are the usual control parameters \cite{Dagotto2001PhysRep}, but pressure has also been varied, producing related changes in the resistive profile \cite{Neumeier1995PRB}. Pressure changes parameters in model Hamiltonians for both EuCd$_2$P$_2$ and the manganites, typically the hopping amplitudes and hence the bandwidth $W$. Although the on-site Hubbard repulsion $U$, being local, is expected to be only weakly affected, the ratio $U/W$ changes because $W$ does, so pressure can drive a metal--insulator-like crossover that may involve percolative transport. Manganite pressure studies have primarily tracked shifts of the equilibrium transition \cite{Baldini2015PNAS,Neumeier1995PRB}. In EuCd$_2$P$_2$ the central effect is dynamical: pressure slows the characteristic relaxation by at least two orders of magnitude between ambient pressure and 5.7~GPa (main text, Fig.~5), without a crystallographic transition in room-temperature diffraction (Fig.~S3).
 
\textbf{Hysteresis, memory, and aging.} Hysteresis loops, pronounced slowing down, and memory and aging effects are established in CMR materials \cite{Sievers2019,Levy2002,Quintero2007}. Loops arise naturally when two competing states, here FM and AFM, are separated by an energy barrier, and in regions of competing states time is needed for spin domains and the lattice to reorganize; if the field changes faster than they can respond, the resistance cannot follow and the CMR effect is reduced for time-dependent fields. The frequency-dependent hysteresis of EuCd$_2$P$_2$ can be viewed as the current-driven counterpart of this effect, with one difference: in the manganites the history is stored in the resistance, so the voltage vanishes with the current, whereas EuCd$_2$P$_2$ retains a voltage at zero current (main text, Fig.~3b). Its form also differs: manganite current- or pulse-driven switching is often abrupt and threshold-like, associated with percolative paths or interfaces \cite{Wu2001PRL,Yang2006PRB,Quintero2007}, whereas in EuCd$_2$P$_2$ the loops are smooth, symmetric under current reversal, and reproducible (main text, Fig.~3; Fig.~S2a), and their area evolves systematically with frequency (Fig.~S2b; main text, Fig.~5). This points to a bulk response set by a characteristic relaxation time, which pressure moves into and across the experimental window in a single stoichiometric crystal. The present measurements do not establish that the branches correspond directly to homogeneous FM and AFM states.
 
\textbf{Long timescales and clusters.} The sub-second relaxation times of EuCd$_2$P$_2$ are characteristic of glassy states with memory effects and of Griffiths-like phases, and are typical of the percolative regime of CMR \cite{Dagotto2001PhysRep}, in which individual polarons lose their identity and clusters of polarons dominate transport. In the manganites, however, Griffiths physics and slow cluster dynamics are intertwined with chemical disorder \cite{Dagotto2001PhysRep,Krivoruchko2016JMMM}. EuCd$_2$P$_2$ has no dopant-induced chemical disorder, although point defects and pressure gradients in the diamond anvil cell cannot be excluded as sources of inhomogeneity; the observation is therefore consistent with theory showing that competing interactions alone can generate glassy dynamics \cite{Schmalian2000PRL}. The data do not by themselves establish a Griffiths phase or a specific cluster mechanism.
 
\textbf{Current as the driving field.} In EuCd$_2$P$_2$, electrical current plays a central role in accessing the nonequilibrium response, whereas in CMR materials the primary control parameter is generally the magnetic field, although current-driven ``colossal electroresistance'' has been observed in La$_{1.2}$Sr$_{1.8}$Mn$_2$O$_7$ \cite{Yang2006PRB}. There, currents of tens of milliamperes drive an abrupt transition from a metallic to an insulating state.
 In EuCd$_2$P$_2$ the response appears at microampere drive, evolves smoothly, and changes systematically with frequency, pressure, and protocol, exposing a relaxation timescale (electrothermal contributions are discussed in Supplementary Note~1). Ref.~\cite{Yang2006PRB} is therefore a precedent for current-sensitive transport in a competing-state system, not a direct analogue.
 
\textbf{Additional low-temperature feature.} The CMR analogy describes the main anomaly at 30--40~K, but not the feature that develops under pressure at 20--30~K (main text, Fig.~2a), which is reproducible across pressures and, to our knowledge, has no manganite counterpart. Several markers of the slow dynamics lie in this window: at 5.7--6~GPa, the relaxation-time maximum (22--26~K) and the negative four-terminal DC voltage (22.5--24.5~K). Its origin and its relation to percolative transport remain open questions.
 
In summary, EuCd$_2$P$_2$ reproduces the hallmarks of CMR phase competition (a sharp resistivity maximum, nearly degenerate FM and AFM configurations, hysteresis, and slow dynamics), but in a stoichiometric crystal, driven by current rather than field, with smooth rather than threshold switching, with a voltage retained at zero current, and with a relaxation time tuned continuously by pressure. This makes it possible to follow the kinetics of competing states, not only their equilibrium balance.

\pagebreak
\FloatBarrier
                         \centering   \section*{Supplementary Figures}

\begin{figure}[H]
\centering
\includegraphics[width=\textwidth]{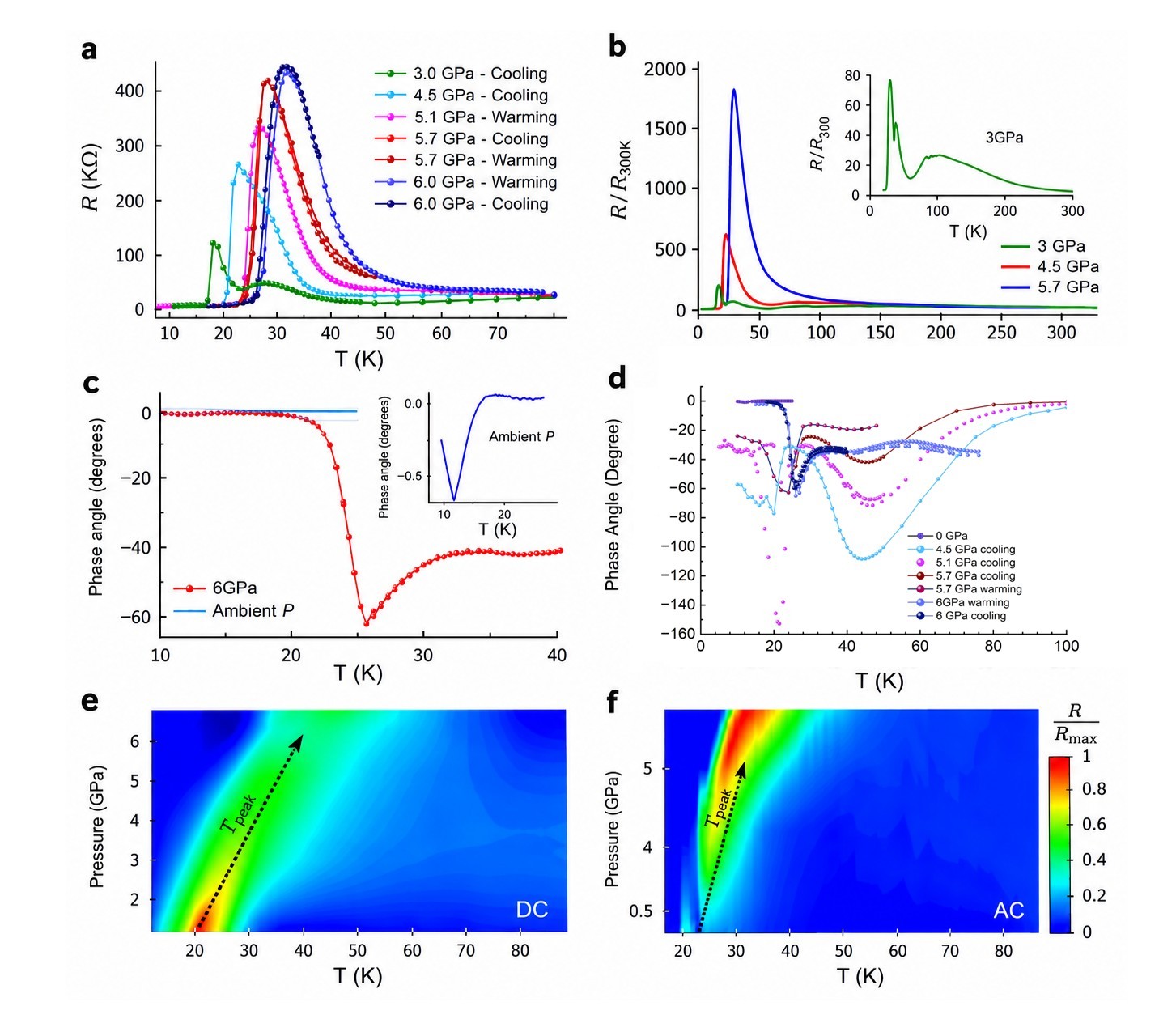}
\captionsetup{width=1.3\textwidth}
\caption{
\textbf{Pressure evolution of equilibrium transport anomalies and slow AC dynamics in EuCd$_2$P$_2$.}
\textbf{a,} Temperature-dependent AC resistance measured during cooling and warming under pressure. The sharp resistive anomaly broadens and shifts to higher temperature with increasing pressure. \textbf{b,} Normalized resistance $R/R_{300K}$ for selected pressures, highlighting the strong growth and broadening of the correlated transport anomaly under compression.  Inset: 3 GPa resistance over the full temperature range showing the low-temperature resistive anomaly associated with magnetic correlations. \textbf{c,} Temperature dependence of the AC phase angle at 6 GPa compared with ambient pressure. A pronounced negative phase response develops near the transport instability at high pressure, whereas the ambient-pressure response remains weak and nearly featureless. Inset: enlarged ambient-pressure phase-angle response. \textbf{d,} Temperature dependence of the phase angle at ambient pressure and under applied pressures of 4.5, 5.1, 5.7, and 6.0~GPa. Data collected upon cooling and warming are shown separately at 5.7 and 6.0~GPa, revealing a distinct phase response in the pressure range where slow dynamics and hysteresis are observed. \textbf{e,f,} Pressure--temperature maps of normalized DC and AC resistance, interpolated between the measured pressures.
 The characteristic resistance anomaly continuously shifts to higher temperature under pressure (dashed arrows). The DC response broadens substantially above $\sim$4.5 GPa, whereas the AC response remains comparatively compact and single valued, highlighting the emergence of pressure-induced non-equilibrium transport under finite electrical drive.
}
\label{Fig:FigS1} 
\end{figure}

\begin{figure}[H]
\centering
\includegraphics[width=\textwidth]{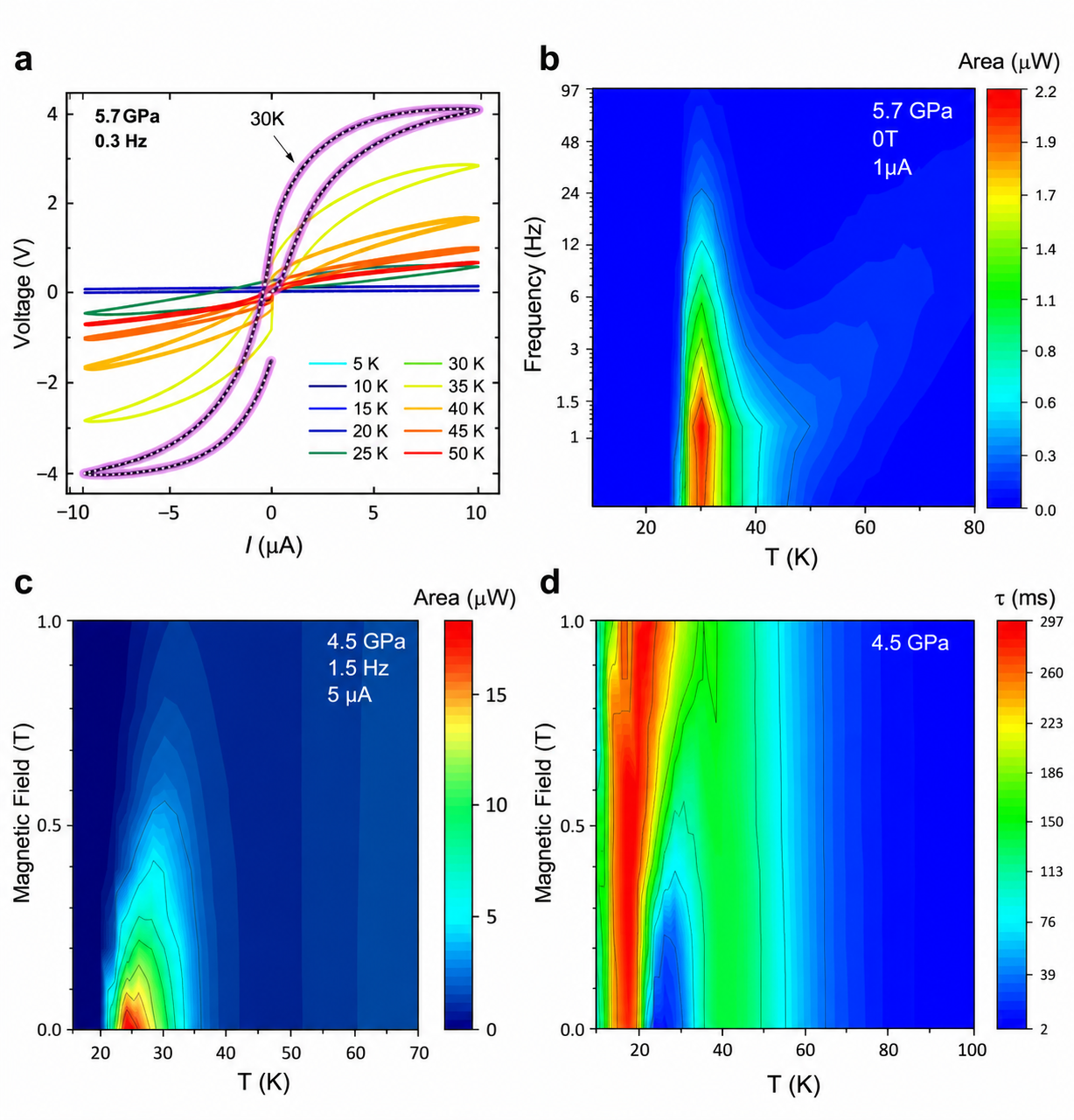}
\captionsetup{width=1.3\textwidth}
\caption{\textbf{Hysteretic transport and slow dynamics in EuCd$_2$P$_2$ at high pressure.} a, Reproducibility of the hysteretic current--voltage response. Current--voltage (I--V) characteristics measured at multiple temperatures under high pressure ($P=5.7$~GPa, $f=$~0.3~Hz), showing the evolution of nonlinear and hysteretic transport. At each temperature, ten consecutive I--V cycles were recorded under identical conditions. For clarity, the repeated cycles at 30~K are displayed individually using distinct symbols and line thicknesses to highlight their overlap, while data at other temperatures are shown as representative traces. The collapse of the 30~K loops onto a single trajectory demonstrates the high reproducibility and stability of the hysteretic response. The absence of cycle-to-cycle variation indicates that the nonlinear transport arises from a well-defined internal state rather than stochastic switching. b, Frequency--temperature dependence of the hysteretic response. Color map of the I--V hysteresis-loop area as a function of temperature and excitation frequency, measured at $P=5.7$~GPa, $B=0$~T, and a current amplitude of 1~$\mu$A. The hysteresis emerges within a narrow temperature window centered near 25--30~K and exhibits a pronounced dependence on excitation frequency, with a maximum near $\sim$1~Hz. c, Magnetic-field--temperature dependence of the hysteretic response. Color map of the I--V hysteresis-loop area as a function of temperature and magnetic field, measured at $P=4.5$~GPa, $f=1.5$~Hz, and a current amplitude of 5~$\mu$A. The hysteresis emerges within a narrow temperature window centered near $\sim$22--27~K. d, Magnetic-field dependence of the characteristic relaxation time at 4.5~GPa. Temperature--magnetic-field map of the characteristic relaxation time $\tau$ extracted from Debye-type fits to the frequency dependence of the hysteresis-loop area. Slow dynamics emerge in a localized region near 20--30~K, coincident with the onset of metastable transport behavior. The maximum in $\tau$ near 20~K persists to at least 1~T, whereas the low-$\tau$ region near 25--30~K is progressively filled in by field, so that the field acts on the slow dynamics more gradually than on the loop area (panel c). Notably, the maximum in $\tau$ occurs systematically below the temperature of the maximum in $R(T)$, indicating that the dominant timescale is not governed by thermal equilibration near the resistive anomaly.}\label{figS2}
\end{figure}

\FloatBarrier
\begin{figure}[htbp]
    \centering
    \makebox[\textwidth][c]{%
        \includegraphics[width=1.3\textwidth]{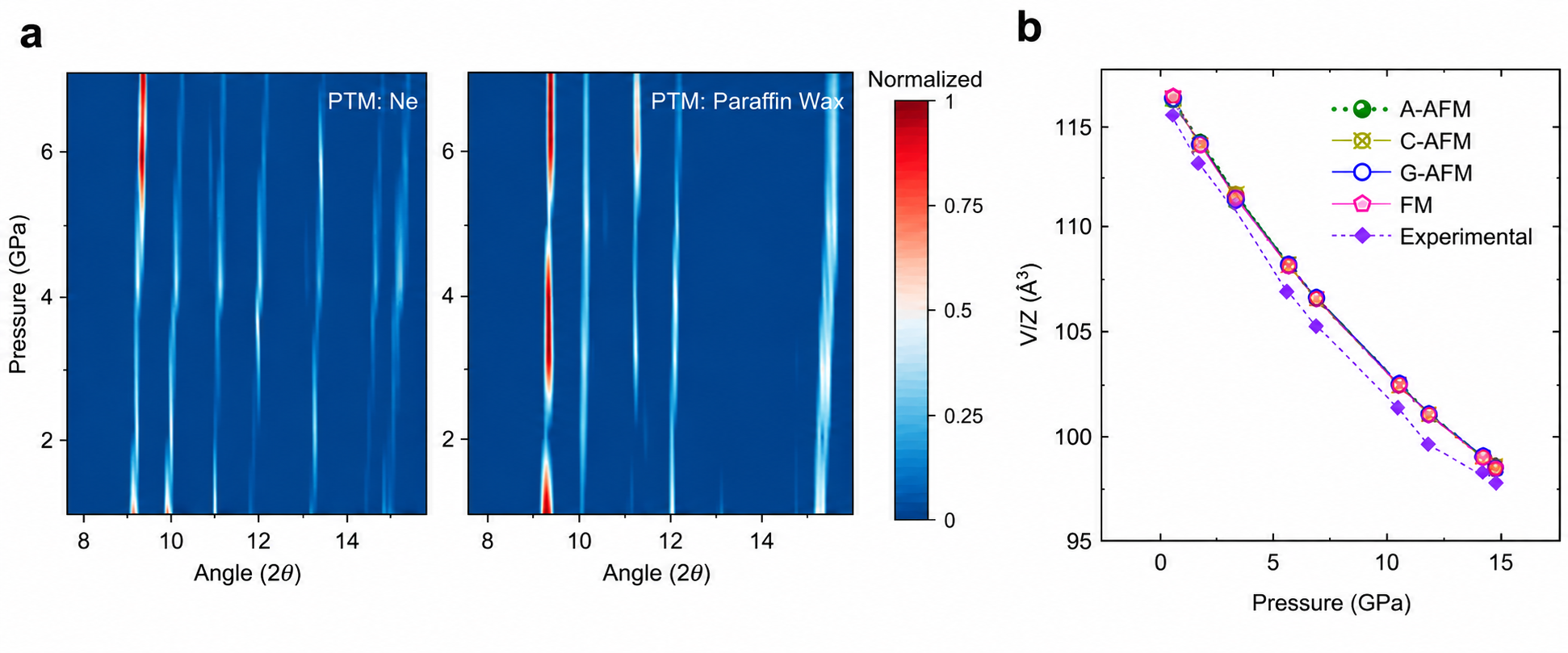}%
    }

    \captionsetup{width=1.3\textwidth}
    \caption{\textbf{Pressure evolution of the structural properties of EuCd$_2$P$_2$.}
\textbf{a,} Normalized intensity map of synchrotron X-ray diffraction as a function of pressure and scattering angle ($2\theta$), obtained from integrated powder diffraction patterns collected at room temperature using two different pressure-transmitting media. The Bragg peaks shift smoothly to higher angles with increasing pressure, indicating continuous lattice compression. No abrupt changes in peak positions, peak splitting, or emergence of new reflections are observed across the measured pressure range, consistent with the absence of a pressure-induced crystallographic phase transition at room temperature. Variations in peak visibility between runs arise from geometrical constraints of the diamond-anvil cell, where sample orientation can limit access to certain reflections.
\textbf{b,} Pressure dependence of the unit-cell volume and lattice parameters of EuCd$_2$P$_2$ from experiment and density functional theory (DFT) calculations between 0 and 15~GPa. Symbols and solid lines show DFT results for the A-AFM, C-AFM, G-AFM, and FM magnetic configurations, while purple dotted lines with diamond symbols represent experimental values extracted from X-ray diffraction measurements. All calculated magnetic configurations exhibit nearly identical monotonic compression with increasing pressure, with volumes differing by less than 1.0~\AA$^3$/formula unit and showing good agreement with experiment, indicating no abrupt volume collapse or structural discontinuity across the investigated pressure range.}

    \label{Fig:ExSIFig3}
\end{figure}

\FloatBarrier
\begin{figure}[htbp]
    \centering
    \makebox[\textwidth][c]{%
        \includegraphics[width=1.3\textwidth]{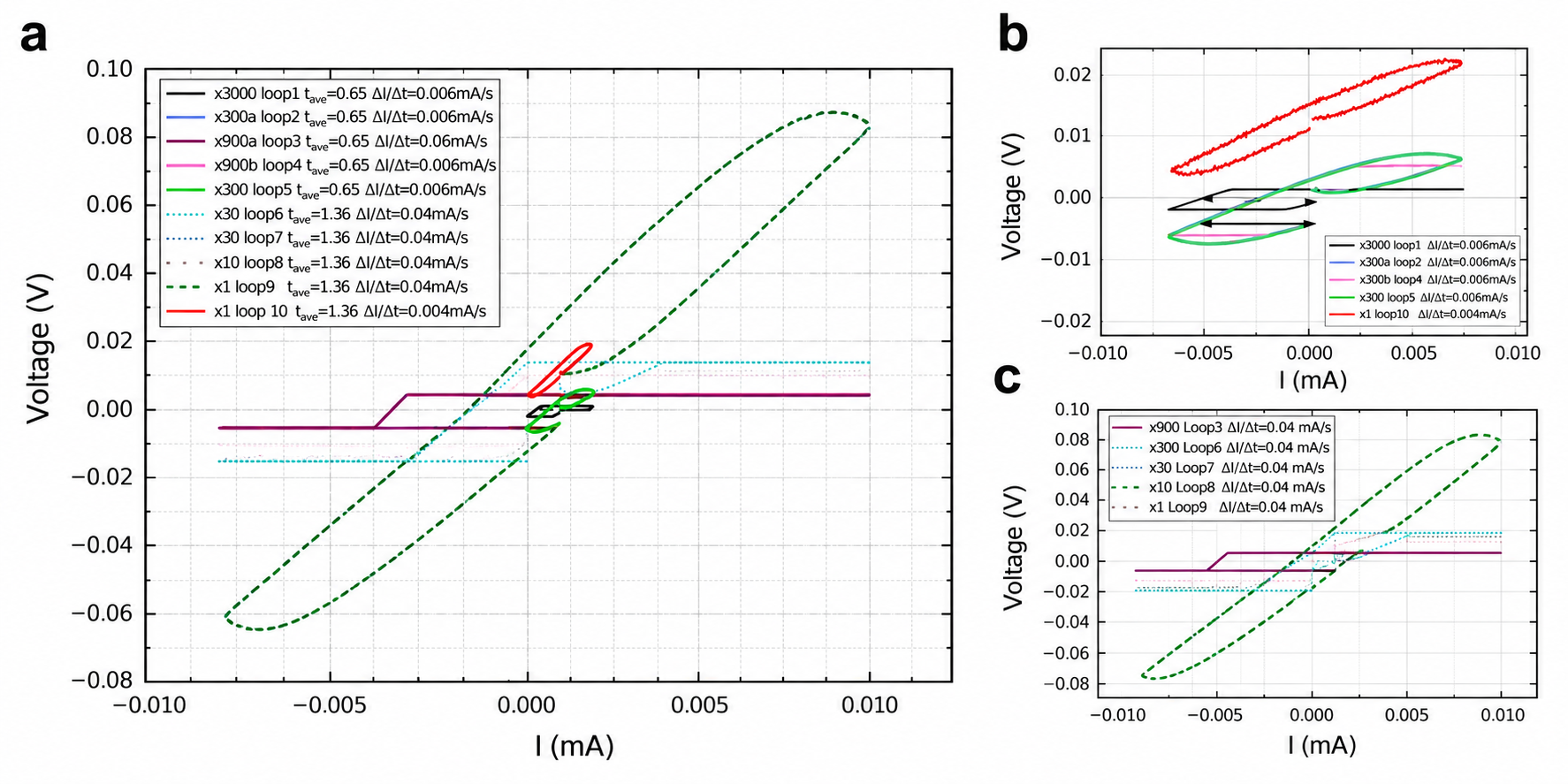}%
    }

    \captionsetup{width=1.3\textwidth}
   \caption{\textbf{I--V loops recorded with different measurement settings at 24~K and 6~GPa.} a, Overlaid I--V loops measured using different amplifier gains, current ranges, averaging times, and sweep rates at 24~K and 6~GPa (protocol in Supplementary Table~S1). At $\pm1$~$\mu$A and fixed sweep rate, loops recorded with different gains (loops 2, 4 and 5) coincide wherever the amplifier output is not saturated, showing that the loop shape is not set by the gain. Traces consisting of flat segments joined by abrupt steps are limited by the amplifier range or by an averaging time comparable to the loop duration (Table~S1) and are not used for analysis. Because sweep rate and current range were changed together in this sequence, these data are not used to assess the rate dependence of the hysteresis, which is established from its frequency dependence at fixed amplitude (Fig.~S2b; main text, Figs.~3d and 5a--c). b,c, Expanded loops for selected current ranges.}
\label{figS4}
\end{figure}


\FloatBarrier
\begin{figure}[htbp]
    \centering
    \makebox[\textwidth][c]{%
        \includegraphics[width=1.3\textwidth]{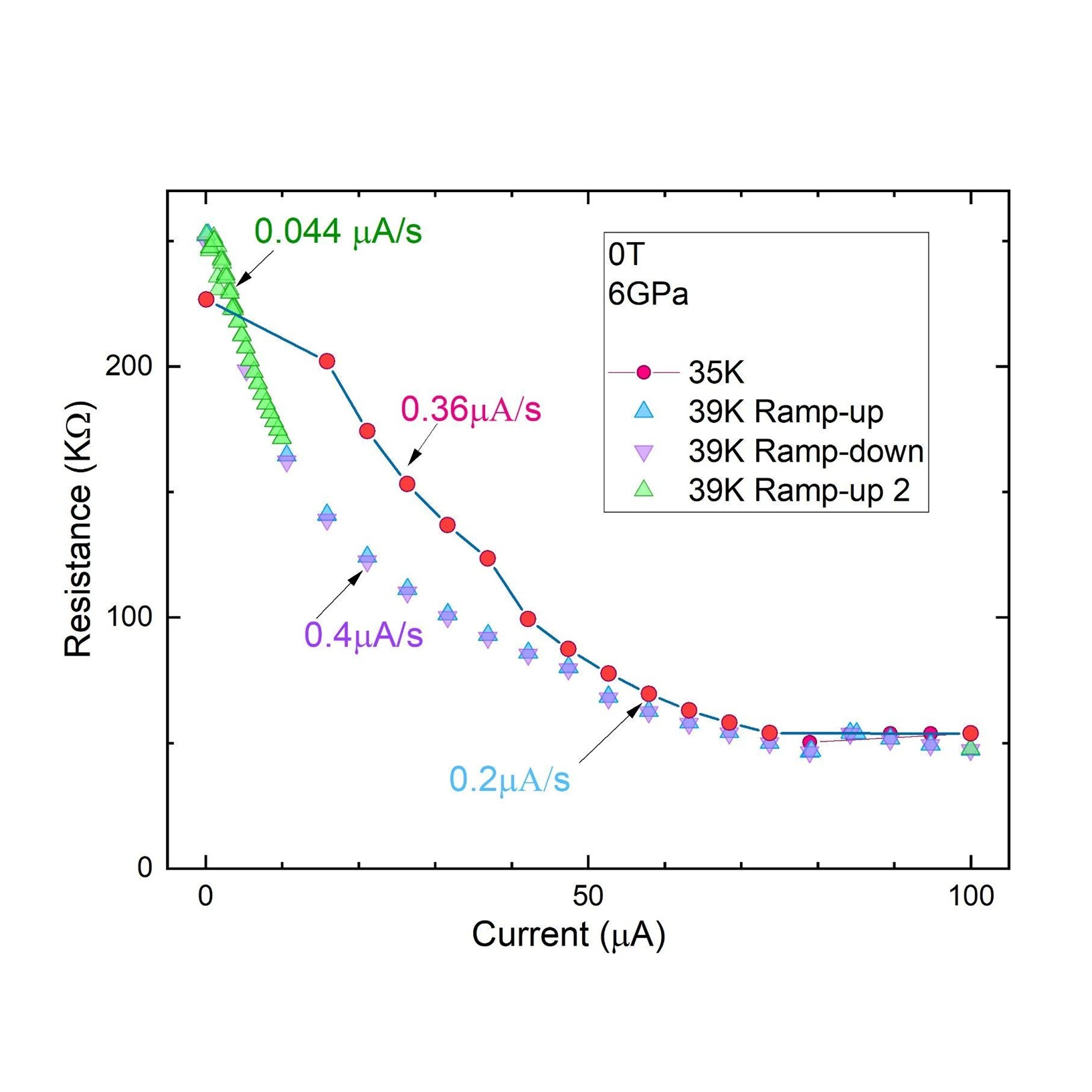}%
    }

    \captionsetup{width=1.3\textwidth}
    \caption{\textbf{Weak sweep-rate dependence of quasi-static DC $R(I)$ measurements.} Resistance as a function of DC current measured at 6~GPa and 0~T for different temperatures and current ramp rates. Data at 35~K (red circles) and 39~K (triangles) show a smooth and reversible suppression of resistance with increasing current. Measurements performed with varying sweep rates (indicated) and ramp directions (ramp-up and ramp-down) collapse onto nearly identical curves, demonstrating minimal dependence on the current ramp rate in quasi-static conditions. This contrasts with the strong rate dependence observed in dynamic I--V hysteresis measurements, indicating that the nonlinear response in DC $R(I)$ primarily reflects steady-state behavior rather than a timescale-dependent process.}\label{figS5}
\end{figure}

\FloatBarrier
\begin{figure}[htbp]
    \centering
    \makebox[\textwidth][c]{%
        \includegraphics[width=1.2\textwidth]{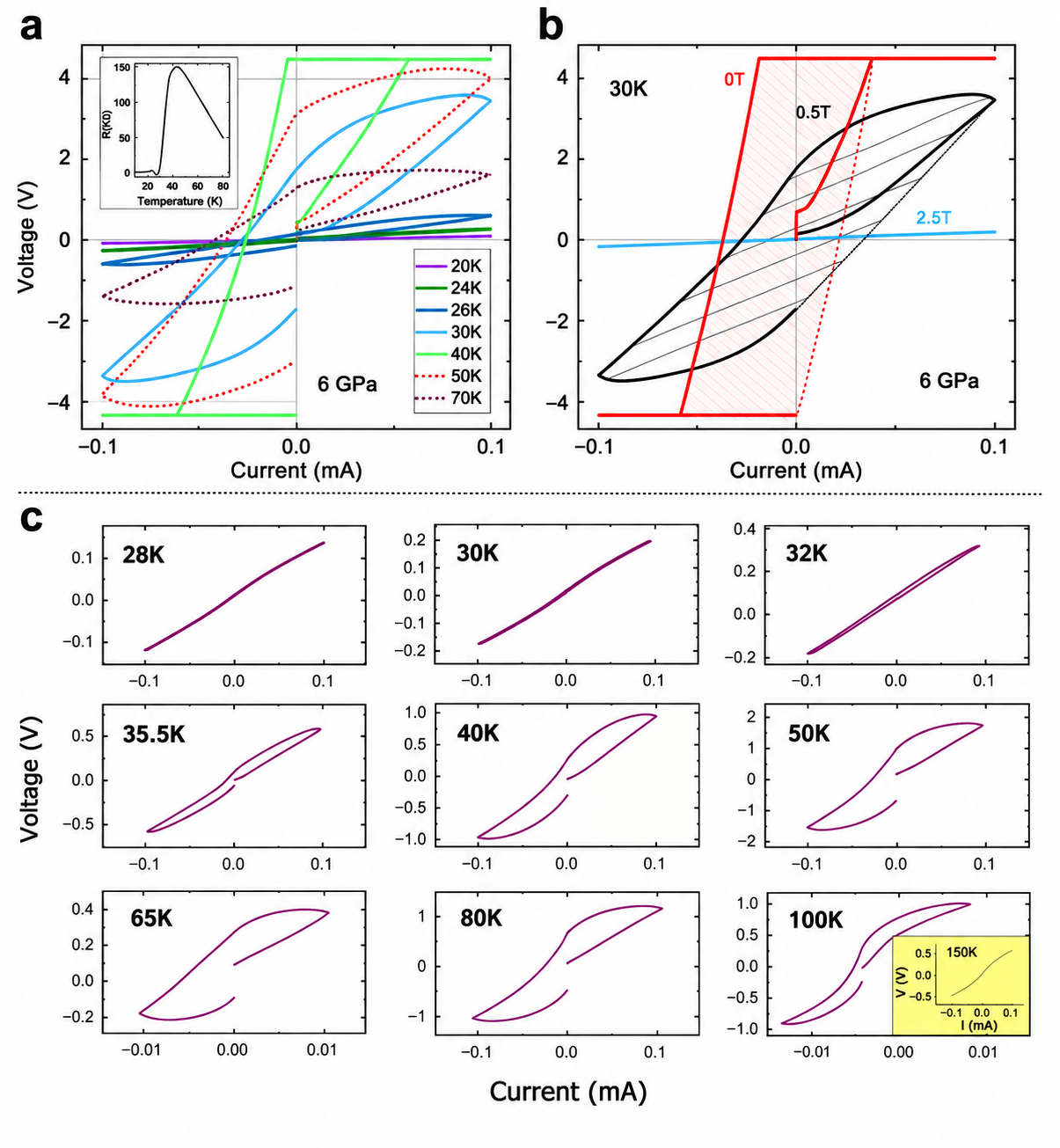}%
    }

    \captionsetup{width=1.2\textwidth}
    \caption{\textbf{Temperature and magnetic-field evolution of nonlinear transport at 6~GPa.} a, Current--voltage (I--V) characteristics ($\pm$0.1~mA) measured at selected temperatures at 6~GPa and 0~T, showing the emergence and evolution of nonlinear and hysteretic transport. The response evolves from a nearly reversible characteristic at low temperature into pronounced open hysteretic loops near 30--50~K, before gradually becoming more reversible again at higher temperature. Inset: equilibrium resistance $R(T)$ highlighting the temperature range of the transport anomaly. b, Magnetic-field dependence of the I--V response at 30~K and 6~GPa. Increasing magnetic field progressively suppresses the hysteretic low-resistance branch and drives the response toward a nearly single-valued characteristic by 2.5~T, demonstrating strong coupling between the metastable transport response and the underlying magnetic state. Traces with flat segments at about $\pm$4.5~V (40~K in a; 0~T in b) reach the voltage limit of the measurement. At these currents, an order of magnitude or more larger than in Figs.~S2, S7 and S8, self-heating may also contribute (Fig.~S5).
c, Temperature evolution of the swept I--V characteristics measured at 6~GPa and 2.5~T. The applied magnetic field strongly suppresses the low-temperature hysteretic response, shifting the nonlinear transport behavior to higher temperature and substantially reducing the loop area near 28--35~K. Residual nonlinear transport persists up to $\sim$100~K before evolving toward an approximately reversible response at higher temperature.}\label{figS6}
\end{figure}

\FloatBarrier
\begin{figure}[htbp]
    \centering
    \makebox[\textwidth][c]{%
        \includegraphics[width=1.3\textwidth]{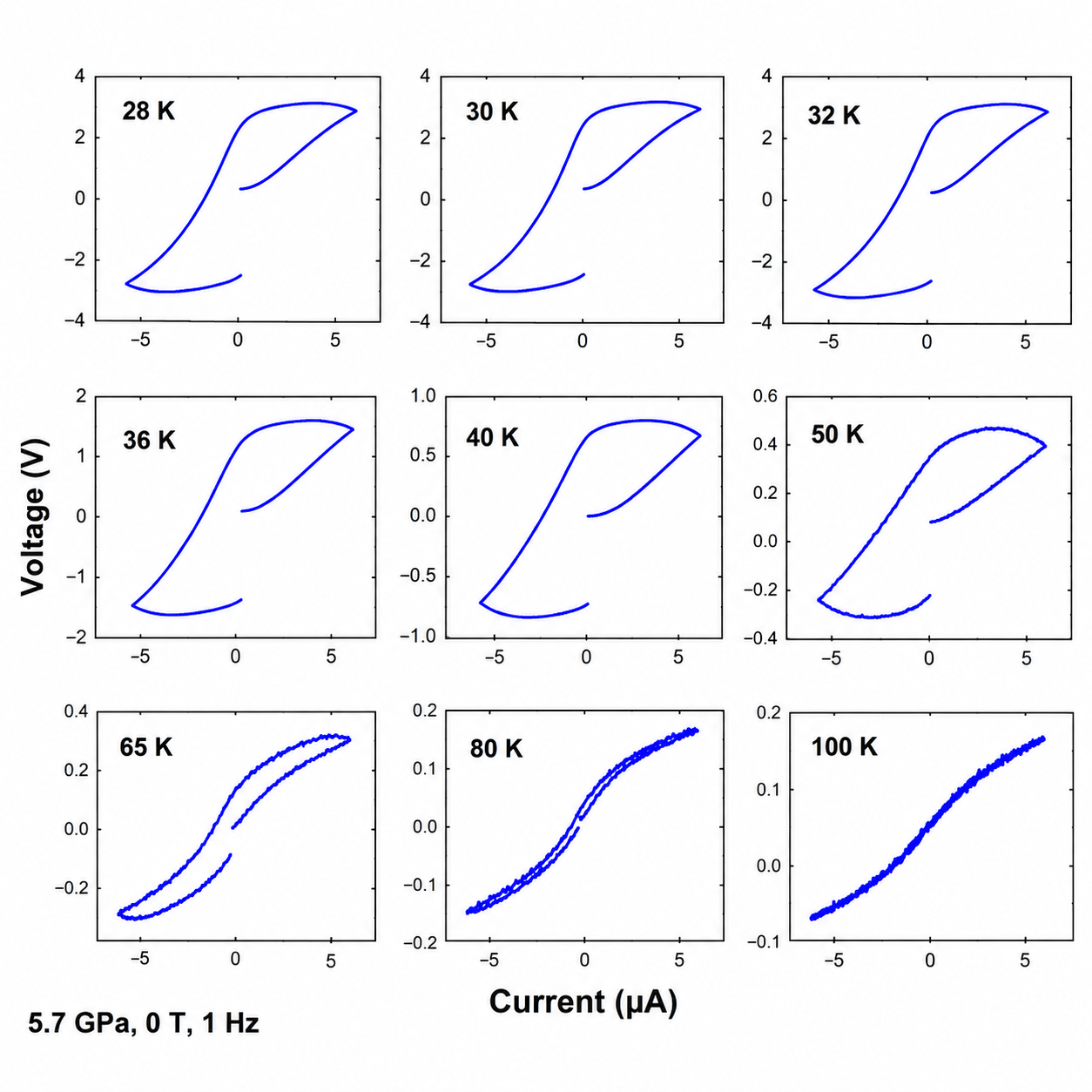}%
    }

    \captionsetup{width=1.3\textwidth}
    \caption{\textbf{Temperature evolution of nonlinear and hysteretic transport at 5.7~GPa.} Current--voltage (I--V) characteristics measured at 5.7~GPa and 0~T using a 1~Hz triangular current drive ($\pm$6~$\mu$A), showing the evolution of the nonlinear transport response as a function of temperature. Pronounced open hysteretic loops are observed between approximately 28 and 65~K, coincident with the pressure-enhanced transport anomaly. The loop area and nonlinearity evolve continuously with temperature, reaching a maximum near the center of the metastable regime before gradually weakening at higher temperature. Above $\sim$80--100~K the response approaches a nearly reversible characteristic. The smooth and systematic evolution of the loop morphology with temperature indicates the emergence of a reproducible non-equilibrium transport state rather than stochastic switching or filamentary behavior.}\label{figS7}
\end{figure}

\FloatBarrier
\begin{figure}[htbp]
    \centering
    \makebox[\textwidth][c]{%
        \includegraphics[width=1.3\textwidth]{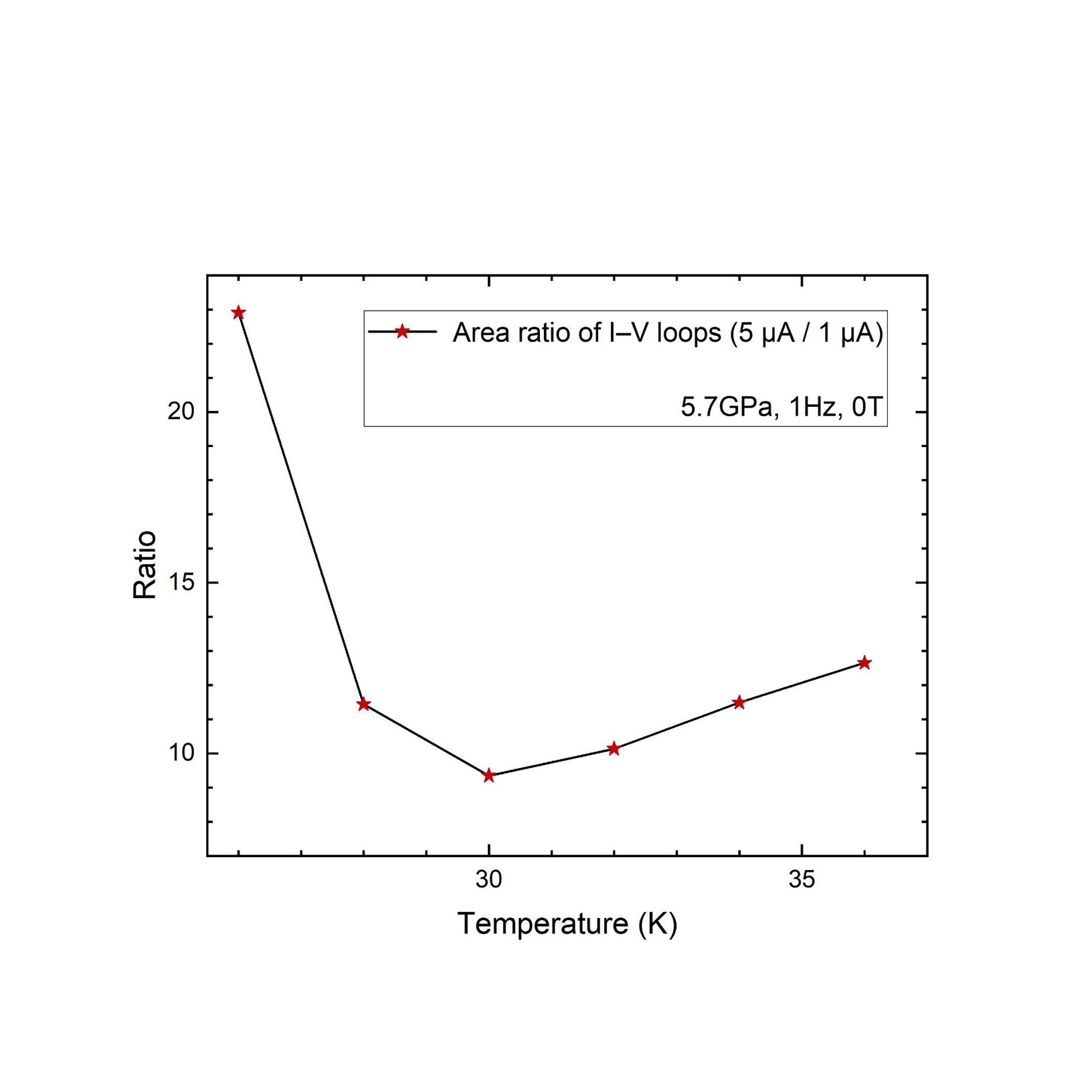}%
    }

    \captionsetup{width=1.3\textwidth}
    \caption{\textbf{Temperature dependence of the current-amplitude scaling of I--V hysteresis.} Ratio of the integrated I--V loop area measured at 5~$\mu$A and 1~$\mu$A as a function of temperature at 5.7~GPa, 1~Hz, and 0~T. For a linear response with a delay the ratio would be 25 (loop area $\propto I^2$); for Joule heating with thermal lag it would be 625 (loop area $\propto I^4$). The measured ratio, 9--23, lies below both: the hysteresis grows more slowly than the square of the current. Its non-monotonic temperature dependence, rising steeply on the low-temperature side of the resistive anomaly and minimal near the peak in the equilibrium resistance, indicates that the hysteresis reflects a temperature-dependent dynamical response rather than a purely electrothermal effect.}\label{figS8}
\end{figure}

\begin{figure}[htbp]
    \centering
    \makebox[\textwidth][c]{%
        \includegraphics[width=1.3\textwidth]{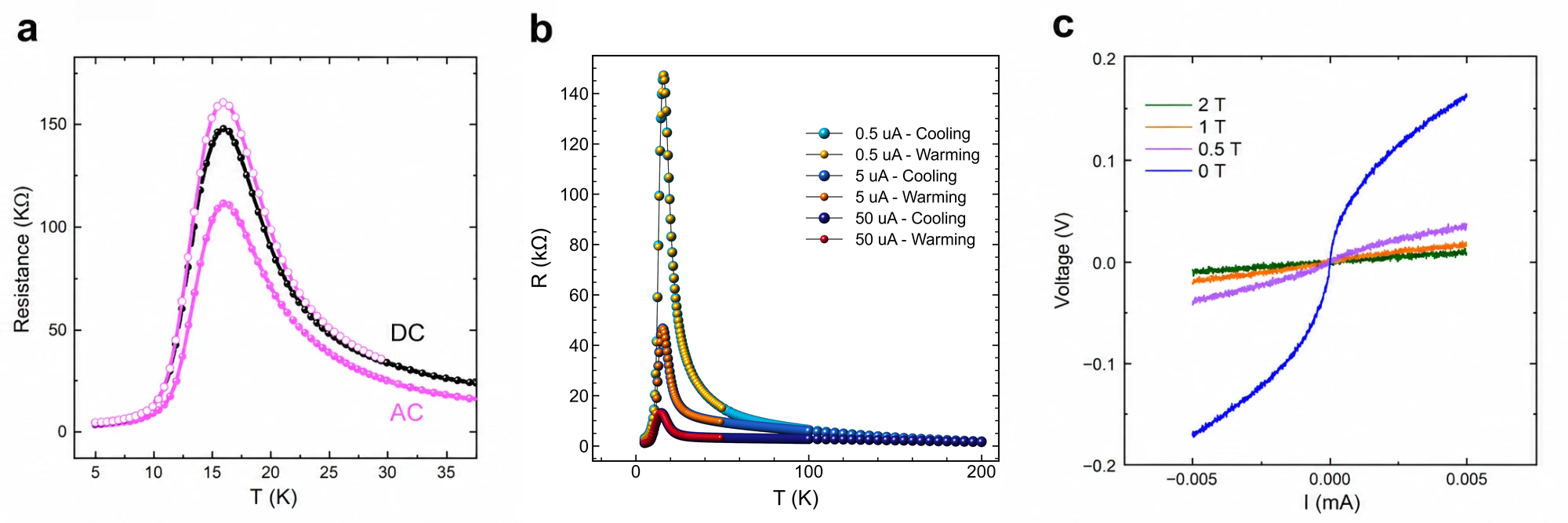}%
    }

    \captionsetup{width=1.3\textwidth}
   \caption{\textbf{Temperature- and current-dependent transport properties of EuCd$_2$P$_2$ at ambient pressure.} a, Comparison of the temperature-dependent resistance measured using DC (black circles) and AC (closed magenta circles, 177~Hz; open magenta circles, 1.5~Hz) at 0.5~$\mu$A. 
Both measurements exhibit a pronounced resistance peak near 16--17~K followed by a decrease upon further warming. The 177~Hz data lie below the 1.5~Hz data by a nearly temperature-independent factor attributed to the measurement (Supplementary Note~3). b, Temperature dependence of the resistance, $R(T)$, measured using DC current for different current amplitudes (0.5, 5, and 50~$\mu$A) during cooling and warming. The resistance anomaly near $T\sim15$~K exhibits a pronounced dependence on the excitation current, with the peak magnitude increasing strongly at lower current amplitudes. Warming and cooling curves coincide at each current. c, Current--voltage (I--V) characteristics measured at 15~K under different applied magnetic fields at ambient pressure. The pronounced nonlinear response at 0~T is progressively suppressed with increasing magnetic field, yielding an approximately linear response at higher fields.}\label{figS9}
\end{figure}

\pagebreak
\begin{figure}[htbp]
    \centering
    \makebox[\textwidth][c]{%
        \includegraphics[width=1.3\textwidth]{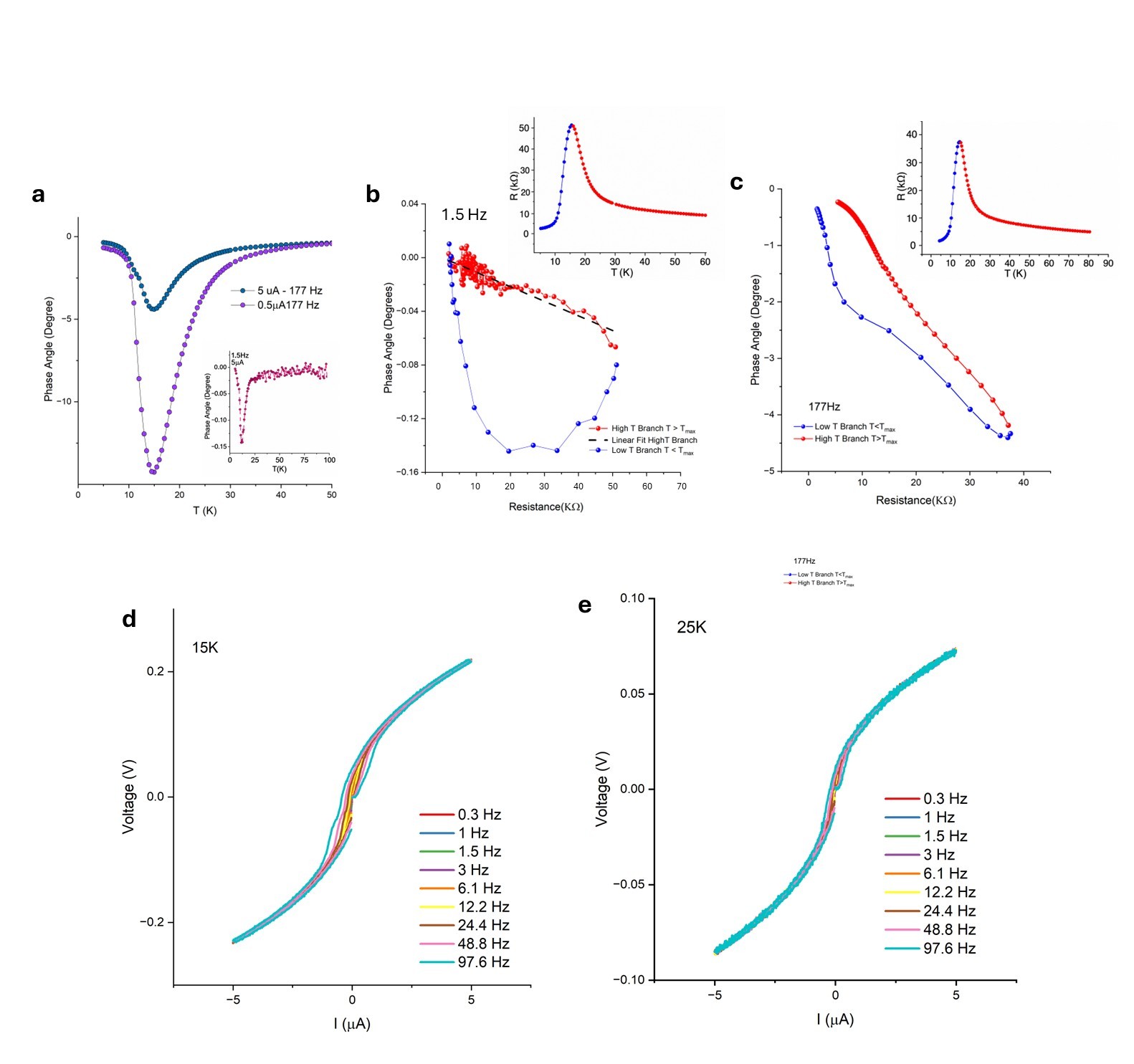}%
    }

    \captionsetup{width=1.3\textwidth}
   \caption{\textbf{Phase and frequency-dependent I--V characteristics at ambient pressure.} a, Phase versus temperature at 177~Hz (5~$\mu$A and 0.5~$\mu$A). Inset: phase versus temperature at 1.5~Hz (5~$\mu$A). b,c, Phase plotted against resistance during a single temperature sweep at (b) 1.5~Hz and (c) 177~Hz. Insets: resistance versus temperature at the respective frequencies. Data above and below the resistance maximum form separate branches; a contribution from the measurement circuit alone would collapse onto a single line, $\phi\propto R$. The dashed line in b is the circuit baseline fitted above 18~K ($C\approx1.9$~nF). d,e, I--V curves measured between 0.3 and 97.6~Hz at 15~K (d) and 25~K (e), including the 97~Hz traces shown in main Fig.~3c. Loops are closed up to $\sim$6~Hz and open weakly above $\sim$25~Hz, consistent with the stray capacitance of the ambient-pressure measurement circuit (Supplementary Note~3).}\label{figS10}
\end{figure}

\pagebreak
\begin{table}[p]
\centering
\captionsetup{width=1\textwidth}
\caption{\textbf{Measurement protocol for I--V loops at 24~K and 6~GPa.} Summary of amplifier gain, current range, averaging time ($t_\mathrm{avg}$), current sweep rate (d$I$/d$t$), loop duration, and delay between successive loops for the sequence of current--voltage measurements shown in Supplementary Fig.~S4. The baseline voltage $V_0$ is obtained by linear extrapolation to zero current using data within $|I|<0.2$~$\mu$A, after removing all explicit $I=0$ points. Uncertainties correspond to the standard error of the intercept, SE($V_0$). The $\pm1$~$\mu$A loops (1, 2, 4, 5) exhibit small offsets, while the $\pm10$~$\mu$A loops (7--9) show a larger baseline that is independent of amplifier gain. Loop 6 marks the crossover between these regimes, and loop 10 demonstrates partial relaxation of the baseline upon reducing sweep rate and current range. Several observations argue against Joule heating as the primary origin of the nonlinear and hysteretic transport observed at 6~GPa. First, the high-resistance state is recovered under AC excitation and at DC bias levels as low as 10~nA, indicating that the suppressed resistance under higher DC bias does not reflect irreversible thermal damage or filamentary conduction. Second, DC sweeps to tens of microamperes produce a smooth, continuous and reversible resistance decrease without discontinuities or hysteresis (Fig.~S5), so any self-heating at high current is gradual and does not produce the hysteresis observed at 1--5~$\mu$A. Finally, the strong suppression of the nonlinear response by magnetic field is inconsistent with a purely thermal mechanism and instead points to a correlated electronic origin.}

\centering
\begin{tabular}{|c|c|c|c|c|c|c|c|c|}
\hline
Loop & Gain & $I$ ($\mu$A) & $t_{\mathrm{avg}}$ (s) &
$dI/dt$ (mA/s) & Duration (s) & Delay (s) & $V_0$ (mV) & Notes \\
\hline
\hline
1 & x3000 & $\pm 1$ & 0.65 & 0.006 & 0.65 & 42.3 &
$0.86 \pm 0.06$ & Initial loop \\
\hline
2 & x300 & $\pm 1$ & 0.65 & 0.006 & 0.65 & 44.0 &
$1.22 \pm 0.18$ & \\
\hline
3 & x900a & $\pm 10$ & 0.65 & 0.06 & 0.65 & 43.4 &
$2.53 \pm 0.81$ & Fast, high bias \\
\hline
4 & x900b & $\pm 1$ & 0.65 & 0.006 & 0.65 & 44.3 &
$0.91 \pm 0.18$ & \\
\hline
5 & x300b & $\pm 1$ & 0.65 & 0.006 & 0.65 & 46.5 &
$0.86 \pm 0.18$ & \\
\hline
6 & x300 & $\pm 10$ & 1.36 & 0.04 & 0.98 & 54.7 &
$6.25 \pm 2.5$ & Transitional state \\
\hline
7 & x30 & $\pm 10$ & 1.36 & 0.04 & 0.98 & 44.1 &
$16.52 \pm 3.16$ & Large loop \\
\hline
8 & x10 & $\pm 10$ & 1.36 & 0.04 & 0.98 & 36.4 &
$16.38 \pm 3.12$ & Large loop, stable \\
\hline
9 & x1 & $\pm 10$ & 1.36 & 0.04 & 0.98 & 41.4 &
$16.77 \pm 3.13$ & Large loop, stable \\
\hline
10 & x1 & $\pm 1$ & 1.36 & 0.004 & 0.98 & -- &
$12.75 \pm 0.11$ & Slow, low bias \\
\hline
\end{tabular}

\label{Tab:table1}
\end{table}

\begin{table}
\caption{\textbf{Nearest-neighbor Eu$^{2+}$--Eu$^{2+}$ distance in EuCd$_2$P$_2$.}
DFT-optimized out-of-plane and in-plane Eu$^{2+}$--Eu$^{2+}$ nearest-neighbor
distances in EuCd$_2$P$_2$.}
\label{Tab:table2}

\centering
\begin{tabular}{|c|c|c|}
\hline
Pressure (GPa) & Out-of-plane distance (\AA) & In-plane distance (\AA) \\
\hline
\hline
0.81 & 7.15 & 4.33 \\
\hline
2.00 & 7.07 & 4.31 \\
\hline
3.62 & 7.02 & 4.28 \\
\hline
5.89 & 6.93 & 4.25 \\
\hline
7.10 & 6.89 & 4.23 \\
\hline
10.80 & 6.78 & 4.18 \\
\hline
12.09 & 6.74 & 4.17 \\
\hline
14.40 & 6.67 & 4.15 \\
\hline
14.90 & 6.66 & 4.14 \\
\hline
\end{tabular}

\end{table}

\clearpage
\pagebreak
\bibliography{sn-bibliography}